\documentclass[11pt]{article}
\usepackage{authblk, amsmath, openbib, graphicx}

\ExplSyntaxOn
\keys_define:nn { manuscript }
  {
    blind .choice:,
    blind / yes .code:n = { \cs_set_eq:NN \nonblind \use_none:n
                            \cs_set_eq:NN \blindonly \use:n },
    blind / no  .code:n = { \cs_set_eq:NN \nonblind \use:n
                            \cs_set_eq:NN \blindonly \use_none:n },
    blind .initial:n = no
  }
\newcommand{\papersetup}[1]{\keys_set:nn { manuscript } {#1}}
\ExplSyntaxOff

\papersetup{blind=no}
\usepackage[round,authoryear]{natbib}
\bibpunct[, ]{(}{)}{;}{a}{}{,}
\usepackage[colorlinks=true,linkcolor=blue,citecolor=blue,urlcolor=blue]{hyperref}
\usepackage{orcidlink}
\usepackage{doi}
\usepackage{amsmath,amssymb}
\usepackage{mathrsfs}
\usepackage{booktabs,dcolumn}
\usepackage{caption}
\usepackage{subcaption}
\usepackage{threeparttable}
\usepackage{rotating}
\usepackage[normalem]{ulem}  
\usepackage{indentfirst}
\usepackage{array}
\usepackage{psfrag}
\usepackage{eso-pic}
\usepackage{type1cm}
\usepackage{bm}
\usepackage{float}
\usepackage{multirow}
\usepackage{silence}
\usepackage{appendix} 

\usepackage{newtxtext,newtxmath} 

\usepackage{xcolor}  

\usepackage{setspace}

\date{}
\begin{document}
\begin{titlepage}
\title{Bayesian Computation and Monte Carlo Evaluation of Hysteretic Threshold Conditional Autoregressive Range Models}

\author[1]{Edward M. H. Lin\orcidlink{0000-0003-3857-0386}%
  \thanks{Corresponding author: Edward M. H. Lin,
  E-mail: \href{mailto:edmhlin@thu.edu.tw}{edmhlin@thu.edu.tw}}}
\author[2]{Cathy W. S. Chen\orcidlink{0000-0001-8727-8168}}

\affil[1]{Department of Statistics, Tunghai University, Taiwan}
\affil[2]{Department of Statistics, Feng Chia University, Taiwan}

\maketitle
\setcounter{page}{1}

\begin{abstract}

We develop Bayesian computation for a Hysteretic Threshold
Conditional Autoregressive Range (HTARR) model with Weibull
innovations, in which distinct entry and exit thresholds
produce path-dependent regime transitions. A blockwise MCMC
sampler combines adaptive Metropolis-Hastings updates with
direct sampling of the discrete delay parameter, accommodating
the likelihood discontinuities induced by the thresholds and
the positivity and stability constraints. Data-dependent threshold priors facilitate estimation,
and joint posterior inference identifies regime assignments
and quantifies uncertainty in the model parameters and multi-step forecasts. A Monte Carlo
study with 500 replications evaluates estimation accuracy,
credible-interval coverage, and regime classification under
correct specification and misspecification. Under hysteresis,
the fitted HTARR model reproduces the frequency and duration
of regime switches more closely than a single-threshold model,
which overstates the number of switches. Empirical applications to the daily ranges of the
S\&P~500 and TAIEX demonstrate that HTARR reduces
excessive regime switching and improves forecasting
accuracy relative to the benchmark models, particularly
for the TAIEX.

\vspace{0.5cm}


\end{abstract}
\end{titlepage}
\section{Introduction}

Although ARCH and GARCH-type models
\citep{engle1982autoregressive,bollerslev1986generalized}
are widely used to model return volatility, they primarily
rely on close-to-close returns and do not directly incorporate
intraday high and low prices. In contrast, the daily price
range captures the extent of intraday price movements,
providing a potentially more informative positive-valued
measure for volatility forecasting
\citep{parkinson1980extreme,alizadeh2002range,brandt2006volatility}.
It provides additional information about market uncertainty, trading intensity,
and sudden market stress that daily returns may miss.
These features motivate the use of conditional autoregressive
range models for capturing and forecasting volatility dynamics.

The conditional autoregressive range framework models the intraday price range through a positive conditional mean process and provides an interpretable alternative to return-based volatility models. The Autoregressive Conditional Duration (ACD) model of \citet{engle1998autoregressive} introduces a multiplicative framework for positive-valued time series with a dynamic conditional mean. Building on this framework, \citet{chou2005forecasting} proposes the Conditional Autoregressive Range (CARR) model, which uses daily high and low prices to obtain a more informative measure of volatility than closing-price returns.
However, conventional linear specifications assume that range persistence remains stable over the entire sample. This assumption may be too restrictive during periods of market stress, when the response of the range to past information changes substantially. To accommodate such nonlinear dynamics, \citet{chen2008volatility} extend the CARR framework through the Threshold Conditional Autoregressive Range (TARR) specification, which allows the model parameters to differ across two regimes determined by a threshold condition.

Hysteretic structures allow for delayed state transitions, thereby preventing unwarranted regime switching. Such frameworks have been widely developed for mean and volatility dynamics \citep{hysteretic2015,lo_buffered_2016,chen2016monte}, with return-series applications explored by \citet{chen2022JFor}, \citet{wang_buffered_2022}, and \citet{chen2024}, among others. Extending this literature to range-based modeling, this paper proposes the Hysteretic Threshold Conditional Autoregressive Range (HTARR) model. The HTARR specification enriches the traditional linear CARR baseline through dual thresholds, regime-dependent persistence, and Weibull-distributed innovations. In this setup, the upper and lower thresholds dictate transitions into high-range and low-range regimes, respectively. The region between them creates a hysteresis band where the existing state persists. This design aligns with the empirical tendency of financial ranges to remain elevated after large shocks, effectively filtering out transitory noise and reducing spurious regime transitions.

We adopt the Weibull distribution for range data due to its
positive support and flexible distributional shapes.
Combined with the hysteretic mechanism and positive conditional
range structure, the HTARR model captures nonlinear range
dynamics, volatility clustering, asymmetry, and persistence
across two regimes. We employ Bayesian inference to estimate
the model parameters, quantify uncertainty, and compare
regime-specific range dynamics. In particular, the Bayesian
framework accommodates the discontinuous likelihood induced
by the threshold parameters and the discrete nature of the
delay parameter, allowing joint posterior inference without
treating the estimated thresholds as fixed.

The paper makes four contributions. First, it specifies the HTARR model and its relation to the linear CARR and single-threshold TARR models, which are obtained as special cases. Second, it develops a blockwise MCMC sampler for the joint posterior of the regime coefficients, the thresholds, the delay, and the Weibull shape, together with a posterior predictive simulation scheme for multi-step forecasts that integrates over parameter and regime uncertainty. Third, a simulation study evaluates the posterior estimates, the frequency and duration of the estimated regimes, and the consequences of fitting the hysteretic model to single-threshold data and the single-threshold model to hysteretic data. Fourth, the methods are illustrated with the daily ranges of the S\&P~500 and the Taiwan Weighted Index (TAIEX). We first show with a CUSUM test and a multiple-break procedure that the linear CARR benchmark is structurally unstable and that, for the S\&P~500, the instability takes the form of a calm episode that the series leaves and later re-enters, which recurrent regimes can describe and permanent breaks cannot. A rolling out-of-sample comparison at horizons of one, five and twenty-two trading days then sets the HTARR model against the linear CARR model, a segmented CARR model re-estimated after structural breaks detected in real time, the TARR model, and a conditional-threshold model whose threshold is a moving quantile of the recent ranges.

The remainder of this paper is organized as follows: Section 2 presents
the statistical specification of the HTARR model. Section 3 details the
Bayesian estimation methodology. Sections 4 and 5 present the simulation
study and the empirical application, respectively. Section 6 concludes
with statistical implications and directions for future research.

\section{The Hysteretic Threshold Conditional Autoregressive Range Model}
\label{sec:htarr_model}

\begin{figure}[!htbp]
\centering
\includegraphics[width=0.95\textwidth]{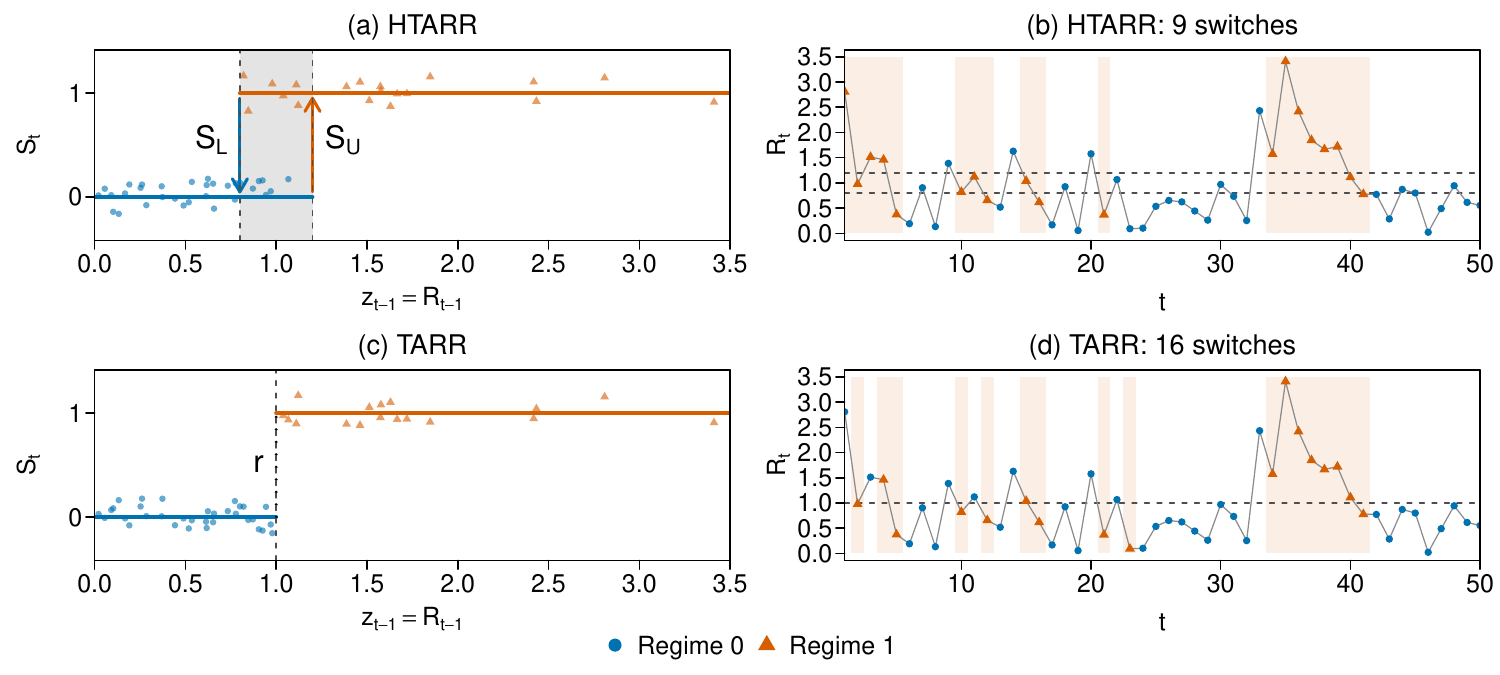}
\caption{Regime switching under HTARR and TARR for a series of $n=50$ observations simulated from the HTARR$(1,1)$ model
using the parameter values in Table~\ref{tab:simu12} ($S_L=0.80$, $S_U=1.20$, $\eta=1.2$, $d=1$, $z_t=R_t$).
(a)~HTARR rule: the regime switches up when $z_{t-1}>S_U$ and down when $z_{t-1}\le S_L$, retaining the previous
regime within the shaded band. (c)~TARR rule with a single threshold $r=1.00$.
(b) and (d)~Simulated series with periods in regime~1 shaded, showing 9 switches under HTARR and 16 under TARR, respectively.}
\label{fig:htarr_tarr}
\end{figure}

The HTARR model incorporates a hysteretic mechanism to
capture path-dependent regime transitions and persistent
range dynamics. Unlike conventional threshold models, HTARR
retains the previous regime when the threshold variable lies
within the hysteresis band $(S_L,S_U]$, allowing for delayed
adjustment to volatility shocks. Figure~\ref{fig:htarr_tarr} applies the HTARR rule and a single-threshold TARR rule with $r=1.00$ to the same $n=50$ observations simulated from the HTARR$(1,1)$ model with the parameter settings in Table~\ref{tab:simu12}.
The comparison illustrates how hysteresis reduces
frequent regime switching and generates more persistent
regime behavior.

Suppose that \(R_t>0\) denotes the price range at time \(t\), for
\(t=1,\ldots,T\). The HTARR\((1,1)\) model is defined as
\begin{equation}
\begin{aligned}
R_t &= \lambda_t \varepsilon_t, \\
\lambda_t
&=
\alpha_0^{(S_t)}
+
\alpha_1^{(S_t)}R_{t-1}
+
\beta_1^{(S_t)}\lambda_{t-1}, \\
S_t
&=
\begin{cases}
0, & \text{if } z_{t-d}\leq S_L,\\
1, & \text{if } z_{t-d}>S_U,\\
S_{t-1}, & \text{if } S_L<z_{t-d}\leq S_U,
\end{cases}
\qquad S_t\in\{0,1\}, \\
\varepsilon_t
&\overset{\mathrm{i.i.d.}}{\sim}
\operatorname{Weibull}\left(
\eta,
\frac{1}{\Gamma\left(1+\eta^{-1}\right)}
\right),
\qquad \eta>0,
\end{aligned}
\label{eq:htarr11}
\end{equation}
for $t = d + 1, \ldots, T$, where \(S_L<S_U\), \(d\) denotes the delay parameter, and \(z_{t-d}\)
is the threshold variable. The state variable \(S_t\)
determines the regime-specific dynamics of the conditional range.
When the threshold variable lies within the hysteresis band
\((S_L,S_U]\), the prevailing regime remains unchanged. Throughout the paper the model is self-exciting, $z_t = R_t$; the same threshold variable is used for the TARR and CoTARR specifications in both the simulation study and the empirical application. The recursion is initialized in the low regime, $S_d = 0$, with $\lambda_1, \ldots, \lambda_d$ set to the sample mean of $R_t$. Given $(S_L,S_U,d)$ and this initial condition, the regime sequence $\{S_t\}$ is a deterministic function of the observed data rather than a latent process; its uncertainty is inherited entirely from the posterior uncertainty about $(S_L,S_U,d)$.

The Weibull distribution has shape parameter \(\eta\) and scale parameter
\(\{\Gamma(1+\eta^{-1})\}^{-1}\), which ensures that
$E(\varepsilon_t)=1$. Conditional on the information set
\(\mathcal{F}_{t-1}\), we have
$E(R_t\mid\mathcal{F}_{t-1})=\lambda_t$. Thus, \(\lambda_t>0\)
represents the conditional mean of the price range.
The regime governing \(\lambda_t\) is determined by comparing the lagged
threshold variable \(z_{t-d}\) with two thresholds, \(S_L\) and \(S_U\),
where \(S_L<S_U\). The indicator \(S_t\) identifies the prevailing regime
according to these threshold conditions, while \(d\) denotes a positive
integer that specifies the delay in the regime-switching mechanism.

We focus on the HTARR$(1,1)$ specification, which provides
a parsimonious representation of range persistence while
allowing for regime-dependent dynamics. To ensure positivity
of the conditional range and stability within each regime,
we impose
\begin{equation*}
\alpha_0^{(s)}>0,\qquad
\alpha_1^{(s)}\geq 0,\qquad
\beta_1^{(s)}\geq 0,\qquad
\alpha_1^{(s)}+\beta_1^{(s)}<1,
\quad s=0,1.
\end{equation*}
These restrictions ensure that $\lambda_t>0$ and that the regime-specific conditional range process is stable within each regime.

Panel~(a) of Figure~\ref{fig:htarr_tarr} shows the path
dependence directly: inside the band, observations with the
same value of $z_{t-1}$ fall in either regime, depending on
the previous state, whereas under the TARR rule in panel~(c)
the regime is a function of $z_{t-1}$ alone. As a result,
HTARR switches regime 9 times against 16 for TARR, which
illustrates the role of hysteresis in reducing frequent
transitions and maintaining regime persistence.

\section{Bayesian Inference}
\label{sec:bayesian_inference}

We employ a Bayesian approach to estimate the parameters of the HTARR model and incorporate prior information in a coherent manner. The likelihood function is derived under the Weibull innovation assumption and accounts for the hysteretic state-transition mechanism. This formulation allows joint inference on the regime-specific dynamic parameters, threshold values, delay parameter, and Weibull shape parameter.

The full parameter vector is defined as $\boldsymbol{\theta}
=
\left(
\boldsymbol{\alpha}_0^\top,
\boldsymbol{\alpha}_1^\top,
\eta,
\mathbf{S}^\top,
d
\right)^\top,$ where $\boldsymbol{\alpha}_s
=
\left(
\alpha_0^{(s)},
\alpha_1^{(s)},
\beta_1^{(s)}
\right)^\top$, $s\in\{0,1\}$.
Here \(\eta\) is the Weibull shape parameter,
\(\mathbf{S}=(S_L,S_U)^\top\) is the threshold vector, and
\(d\in\{1,\ldots,d_0\}\) is the delay parameter.
The Bayesian formulation jointly estimates the hysteresis thresholds, discrete delay parameter, regime-specific dynamics, Weibull shape parameter, and hence the implied regime sequence, while fully accounting for uncertainty in these interconnected model components.

Under the unit-mean Weibull specification, let $\eta>0$ denote the shape
parameter and define the scale parameter as
$c=\{\Gamma(1+1/\eta)\}^{-1}$. This choice ensures that
$E(\varepsilon_t)=1$. Therefore, the conditional likelihood function of
the HTARR model is
\begin{equation}
L(\boldsymbol{\theta})
=\prod_{t=\delta+1}^{T} f(R_t\mid\mathcal{F}_{t-1},\boldsymbol{\theta})
=\prod_{t=\delta+1}^{T}
\frac{\eta}{R_t}
\left\{\frac{R_t\,\Gamma(1+1/\eta)}{\lambda_t}\right\}^{\eta}
\exp\left[-\left\{\frac{R_t\,\Gamma(1+1/\eta)}{\lambda_t}\right\}^{\eta}\right],
\label{eq:htarr_likelihood}
\end{equation}

where
$\mathbf{R}_{\delta+1:T}=(R_{\delta+1},\ldots,R_T)^\top$,
$\delta=\max(1,d_0)$ for the HTARR$(1,1)$ model, and
$\Gamma(\cdot)$ denotes the Gamma function.

\subsection{Prior specification}\label{prior-setting}
Let
$\boldsymbol{\alpha}_s=
(\alpha_0^{(s)},\alpha_1^{(s)},\beta_1^{(s)})^\top$
denote the parameter vector for regime $s\in\{0,1\}$. We assign
independent priors to $\boldsymbol{\alpha}_s$ over the admissible region
\begin{equation*}
\mathcal{G}
=
\left\{
\alpha_0^{(s)}>0,\;
\alpha_1^{(s)}\geq 0,\;
\beta_1^{(s)}\geq 0,\;
\alpha_1^{(s)}+\beta_1^{(s)}<1
\right\}.
\end{equation*}
Thus,
$\boldsymbol{\alpha}_s\sim
\pi_s(\boldsymbol{\alpha}_s)
I(\boldsymbol{\alpha}_s\in\mathcal{G})$,
which preserves positivity and regime-specific stability.

For the Weibull shape parameter, we adopt a lognormal prior,
$\eta\sim\mathcal{LN}(\mu_\eta,\sigma_\eta^2)$, where
$\mathcal{LN}(\mu_\eta,\sigma_\eta^2)$ denotes the lognormal
distribution with mean $\mu_\eta$ and variance
$\sigma_\eta^2$ on the logarithmic scale.
We specify a large value for $\sigma_\eta^2$ to obtain
a diffuse prior that accommodates a wide range of
skewness and tail behavior while ensuring that $\eta$
remains positive. Normalizing the Weibull innovations
to have unit mean ensures that $\lambda_t$ remains
the conditional mean of $R_t$.

We adopt a data-dependent prior for the threshold parameters
based on the empirical distribution of the threshold variable
$z_t$. Data-dependent priors are particularly useful in complex
threshold models, as they help restrict the threshold parameters
to plausible regions, reduce the risk of insufficient
observations in individual regimes, and facilitate posterior
computation. Let $Q_z(u)$ denote the empirical $u$th quantile.
We specify
\begin{equation}
\begin{aligned}
S_L &\sim U\left[Q_z(\zeta),Q_z(1-2\zeta)\right],\\
S_U\mid S_L
&\sim U\left[
Q_z\left\{F_z(S_L)+\zeta\right\},Q_z(1-\zeta)
\right],
\end{aligned}
\label{eq:thv_prior}
\end{equation}
where $F_z(S_L)$ denotes the empirical cumulative probability
at $S_L$, and $0<\zeta<1/3$ controls the minimum separation
between the thresholds and their distances from the sample
extremes on the probability scale.
This specification maintains the ordering $S_L<S_U$
while preserving uncertainty about the threshold locations
and the hysteresis band width. Although the construction
uses the observed data to specify the prior bounds,
such a practice is common in Bayesian threshold modeling
\citep{chen2006threshold,hysteretic2015}.

The delay parameter takes values in $\mathcal{D}=\{1,\ldots,d_0\}$ with $d_0=3$ and prior probabilities $\Pr(d=i)=(4-i)/6$, $i=1,2,3$, which favor shorter delays while keeping longer delays possible.

\subsection{Full Conditional Posterior Distributions}
\label{sec:conditional_posteriors}

The discontinuities in the likelihood induced by the threshold
parameters, together with the discrete nature of the delay
parameter, yield a nonstandard posterior distribution for
the HTARR model. We update the regime-specific coefficients,
Weibull shape parameter, thresholds, and delay parameter in
separate blocks. Let $\boldsymbol{\theta}_{-\psi}$ denote
all model parameters excluding the block $\psi$ under
consideration.
For regime $s\in\{0,1\}$, the full conditional posterior of
$\boldsymbol{\alpha}_s$
is
\begin{equation}
\pi\left(
\boldsymbol{\alpha}_s
\mid
\mathbf{R}_{\delta+1:T},
\boldsymbol{\theta}_{-\boldsymbol{\alpha}_s}
\right)
\propto
L\left(
\mathbf{R}_{\delta+1:T}
\mid
\boldsymbol{\theta}
\right)
\pi_s(\boldsymbol{\alpha}_s)
I(\boldsymbol{\alpha}_s\in\mathcal{G}),
\end{equation}
where $\mathcal{G}$ denotes the positivity and stability region.

For the Weibull shape parameter $\eta$, the full conditional posterior is
\begin{equation}
\pi\left(
\eta
\mid
\mathbf{R}_{\delta+1:T},
\boldsymbol{\theta}_{-\eta}
\right)
\propto
L\left(
\mathbf{R}_{\delta+1:T}
\mid
\boldsymbol{\theta}
\right)
\pi(\eta),
\qquad \eta>0.
\end{equation}

For the threshold vector $\mathbf{S}=(S_L,S_U)^\top$, the full conditional posterior is
\begin{align}
\pi\left(
\mathbf{S}
\mid
\mathbf{R}_{\delta+1:T},
\boldsymbol{\theta}_{-\mathbf{S}}
\right)
&\propto
L\left(
\mathbf{R}_{\delta+1:T}
\mid
\boldsymbol{\theta}
\right)
\pi(S_L)\pi(S_U\mid S_L)
\nonumber\\
&\quad\times
I\left\{
Q_z(\zeta)\leq S_L\leq Q_z(1-2\zeta)
\right\}
\nonumber\\
&\quad\times
I\left[
Q_z\{F_z(S_L)+\zeta\}\leq S_U\leq Q_z(1-\zeta)
\right].
\end{align}
This data-dependent support preserves the ordering $S_L<S_U$
and avoids threshold configurations that produce sparsely
populated regimes.

For the discrete delay parameter $d$, the full conditional
posterior is available in normalized form:
\begin{equation}
\Pr\left(
d=j
\mid
\mathbf{R}_{\delta+1:T},
\boldsymbol{\theta}_{-d}
\right)
=
\frac{
L\left(
\mathbf{R}_{\delta+1:T}
\mid
d=j,\boldsymbol{\theta}_{-d}
\right)\Pr(d=j)
}{
\displaystyle
\sum_{\ell=1}^{d_0}
L\left(
\mathbf{R}_{\delta+1:T}
\mid
d=\ell,\boldsymbol{\theta}_{-d}
\right)\Pr(d=\ell)
},
\qquad j=1,\ldots,d_0.
\end{equation}

These full conditional distributions allow joint posterior inference on the regime-specific persistence, hysteresis-band width, delay parameter, and Weibull shape parameter while accounting for uncertainty in all remaining model components.

\subsection{Posterior Computation}
\label{sec:posterior_computation}
Discontinuities in the likelihood induced by the threshold
parameters, the discrete nature of the delay parameter, and the positivity and stability constraints on the remaining
parameters lead to a nonstandard posterior distribution.
We employ a blockwise MCMC algorithm tailored to the HTARR
specification. At each iteration, we sample the delay
parameter $d$ directly from its normalized discrete full
conditional distribution and update the regime-specific
coefficients, Weibull shape parameter, and threshold
parameters using an adaptive Metropolis-Hastings scheme.

During the initial burn-in period, we use random-walk
Metropolis-Hastings updates to explore the posterior
distribution and assess mixing through trace plots and
autocorrelation functions. To address slow mixing in some
parameter blocks, we adopt the adaptive Metropolis-Hastings
scheme of \citet{chen2006threshold}. Specifically, the
algorithm employs random-walk proposals during burn-in
and subsequently switches to an independence Kernel
Metropolis-Hastings sampler with a proposal distribution
constructed from the estimated posterior mean and covariance
matrix. This adaptive strategy aims to improve sampling
efficiency and reduce serial dependence in the retained
posterior draws.

\section{Simulation Study}\label{simulation-study}

\subsection{Simulation Design}\label{sec:simu_setup}

We conduct a simulation study to assess the estimation
accuracy and posterior uncertainty of the proposed HTARR
model under correct specification and misspecification.
For each simulation setting, we generate 500 independent
time series with sample sizes of $n=1000$ or $2000$.
For each simulated series, we run the MCMC algorithm for
20,000 iterations and discard the first 8,000 as burn-in.
The remaining 12,000 posterior draws form the basis for
posterior inference and performance evaluation.
Starting values are marked by a superscript $[0]$. The regime-specific
coefficients start at
$(\boldsymbol{\alpha}_0^{[0]\top},\boldsymbol{\alpha}_1^{[0]\top})
=(0.05,\,0.10,\,0.80,\,0.11,\,0.19,\,0.71)$,
where $\boldsymbol{\alpha}_s=(\alpha_0^{(s)},\alpha_1^{(s)},\beta_1^{(s)})^\top$,
while the thresholds start at the empirical quantiles of
the threshold variable, $S_L^{[0]}=Q_z(0.2)$ and
$S_U^{[0]}=Q_z(0.8)$. The delay starts at $d^{[0]}=3$, the largest
admissible delay under $d_0=3$, and the Weibull shape parameter starts at
$\eta^{[0]}=1$, the exponential special case.
The regime-specific coefficients therefore start at their true values,
whereas the thresholds, the delay, and the shape parameter start at
data-based or default values rather than at the truth; the convergence
checks described below are informative mainly about the latter
parameters.

All random-walk Metropolis-Hastings step sizes are
initialized at $0.1$ and adjusted at iteration $1{,}000$
to target an acceptance rate of $40\%$. After burn-in,
we replace the random-walk proposals for
$\boldsymbol{\alpha}_0$ and $\boldsymbol{\alpha}_1$
with independence-kernel proposals, using the means
and covariance matrices estimated from the burn-in draws.

The regime-specific coefficients follow uniform priors
over the positivity and stability region $\mathcal{G}$
defined in Section~\ref{prior-setting}.
For the delay parameter, we specify a discrete prior
on $\{1,2,3\}$ with probabilities
$(1/2,\,1/3,\,1/6)$, favoring shorter delays.
For the Weibull shape parameter, we adopt a diffuse
lognormal prior, $\eta\sim\mathcal{LN}(0,10^{2})$.
We use the same prior specifications across all
simulation replications and empirical applications.

Before conducting the full simulation experiment, one simulated dataset from
each model specification is used to assess the convergence and mixing
behavior of the MCMC algorithm. Convergence is examined using trace plots and
autocorrelation function plots for all model parameters. The trace plots are
inspected for stable fluctuations around a constant level without persistent
trends, while the autocorrelation function plots are used to evaluate the
dependence among successive posterior draws. The diagnostic results indicate
that the chains reach a stable region after the burn-in period and exhibit
satisfactory mixing. Based on these preliminary checks, the same MCMC
configuration is applied to all $500$ simulation replications.

\subsection{Parameter Estimation}\label{sec:simu_perf}

Table~\ref{tab:simu12} summarizes the posterior estimates
across simulation replications. Mean, Med., and Std.\
denote the averages of the posterior means, medians, and
standard deviations, respectively. The credible interval
endpoints correspond to the average 2.5\% and 97.5\%
posterior quantiles.

The posterior means and medians are generally close to
the true parameter values, particularly for the regime-specific
coefficients and the Weibull shape parameter. Increasing the
sample size generally reduces bias and posterior uncertainty.
The threshold estimates exhibit greater posterior uncertainty,
with $S_U$ showing an upward bias that diminishes as the
sample size increases. The proportion of replications in which
the posterior mode correctly identifies the true delay $d=1$
increases from 84.6\% to 94.0\%.

Table~\ref{tab:simu_freq} summarizes the estimation accuracy
of the posterior means in terms of bias and root mean
squared error (RMSE), along with the empirical coverage of the 95\% credible intervals.
As the sample size increases, the absolute bias decreases or remains unchanged for all parameters, while the RMSE generally decreases.
Among the model parameters, $S_U$ exhibits the largest
absolute bias, which decreases as the sample size increases.
The regime levels $\lambda^{(0)*}$ and $\lambda^{(1)*}$
are reported for reference.
At $n=2000$, the empirical coverage probabilities are
generally close to or above the nominal level of 95\%,
except for $\alpha_1^{(0)}$, which has a coverage
probability of 83\%.

\begin{table}
\footnotesize
\centering
\caption{Posterior summaries for the correctly specified
HTARR model (500 replications).}
\label{tab:simu12}
\setlength{\tabcolsep}{4pt}
\renewcommand{\arraystretch}{0.7}
\begin{threeparttable}
\begin{tabular}{
    l
    c
    cccc
    cccc
}
\toprule
&
& \multicolumn{4}{c}{$n=1000$}
& \multicolumn{4}{c}{$n=2000$} \\
\cmidrule(lr){3-6}
\cmidrule(lr){7-10}

Parameter
& True
& Mean
& Med.
& Std.
& 95\% Credible interval
& Mean
& Med.
& Std.
& 95\% Credible interval \\
\midrule

$\alpha_{0}^{(0)}$
& 0.05
& 0.0641 & 0.0614 & 0.0228 & $(0.0279,\ 0.1151)$
& 0.0537 & 0.0527 & 0.0140 & $(0.0294,\ 0.0838)$ \\

$\alpha_{1}^{(0)}$
& 0.10
& 0.1294 & 0.1290 & 0.0469 & $(0.0431,\ 0.2208)$
& 0.1138 & 0.1134 & 0.0324 & $(0.0540,\ 0.1769)$ \\

$\beta_{1}^{(0)}$
& 0.80
& 0.7636 & 0.7681 & 0.0465 & $(0.6620,\ 0.8430)$
& 0.7892 & 0.7907 & 0.0266 & $(0.7333,\ 0.8371)$ \\

\addlinespace[2pt]

$\alpha_{0}^{(1)}$
& 0.11
& 0.1188 & 0.1226 & 0.0484 & $(0.0238,\ 0.1939)$
& 0.1158 & 0.1183 & 0.0431 & $(0.0309,\ 0.1861)$ \\

$\alpha_{1}^{(1)}$
& 0.19
& 0.2156 & 0.2127 & 0.0600 & $(0.1049,\ 0.3402)$
& 0.2073 & 0.2064 & 0.0394 & $(0.1331,\ 0.2877)$ \\

$\beta_{1}^{(1)}$
& 0.71
& 0.6829 & 0.6901 & 0.0815 & $(0.5052,\ 0.8244)$
& 0.6929 & 0.6957 & 0.0536 & $(0.5800,\ 0.7900)$ \\

\addlinespace[2pt]

$S_L$
& 0.80
& 0.8166 & 0.7799 & 0.3787 & $(0.2279,\ 1.6258)$
& 0.8011 & 0.7846 & 0.2970 & $(0.2910,\ 1.4032)$ \\

$S_U$
& 1.20
& 1.3942 & 1.3739 & 0.3184 & $(0.8209,\ 2.0166)$
& 1.3051 & 1.2862 & 0.2060 & $(0.9607,\ 1.7463)$ \\

$\eta$
& 1.20
& 1.2032 & 1.2030 & 0.0299 & $(1.1450,\ 1.2623)$
& 1.2032 & 1.2031 & 0.0211 & $(1.1622,\ 1.2448)$ \\

$\lambda^{(0)*}$
& 0.50
& 0.6859 & 0.6426 & 0.1960 & $(0.4379,\ 1.1897)$
& 0.6093 & 0.5845 & 0.1198 & $(0.4512,\ 0.9121)$ \\

$\lambda^{(1)*}$
& 1.10
& 1.3404 & 1.2667 & 0.6010 & $(0.4005,\ 2.8030)$
& 1.2167 & 1.1997 & 0.3867 & $(0.4975,\ 2.0565)$ \\

$d^{\dagger}$
& 1
& 1 & -- & -- & --
& 1 & -- & -- & -- \\

\bottomrule
\end{tabular}
\begin{tablenotes}[flushleft]
\footnotesize
\item[]
$\lambda^{(i)*}=\alpha_{0}^{(i)}/
(1-\alpha_{1}^{(i)}-\beta_{1}^{(i)})$, $i=0,1$, is the unconditional mean range implied by the regime-$i$ coefficients.
\item[$\dagger$]
The posterior mode equals the true delay $d=1$ in 84.6\%
and 94.0\% of replications for $n=1000$ and $n=2000$,
respectively.
\end{tablenotes}
\end{threeparttable}
\end{table}

\begin{table}[!ht]
\footnotesize
\centering
\renewcommand{\arraystretch}{0.8}
\setlength{\tabcolsep}{12pt}
\begin{threeparttable}
\caption{\small Bias, RMSE, and coverage probability (CP) for the
correctly specified HTARR model (500 replications).}
\label{tab:simu_freq}
\begin{tabular}{lcrrcrrc}
\toprule
 & & \multicolumn{3}{c}{$n=1000$}
   & \multicolumn{3}{c}{$n=2000$} \\
\cmidrule(lr){3-5}\cmidrule(lr){6-8}
Parameter & True & Bias & RMSE & CP & Bias & RMSE & CP \\
\midrule
$\alpha_{0}^{(0)}$ & 0.05 & $0.0141$  & 0.0275 & 0.948 & $0.0037$  & 0.0147 & 0.940 \\
$\alpha_{1}^{(0)}$ & 0.10 & $0.0294$  & 0.0550 & 0.890 & $0.0138$  & 0.0406 & 0.830 \\
$\beta_{1}^{(0)}$  & 0.80 & $-0.0364$ & 0.0621 & 0.900 & $-0.0108$ & 0.0295 & 0.914 \\
$\alpha_{0}^{(1)}$ & 0.11 & $0.0088$  & 0.0232 & 0.994 & $0.0058$  & 0.0239 & 0.994 \\
$\alpha_{1}^{(1)}$ & 0.19 & $0.0256$  & 0.0556 & 0.966 & $0.0173$  & 0.0436 & 0.948 \\
$\beta_{1}^{(1)}$  & 0.71 & $-0.0271$ & 0.0762 & 0.976 & $-0.0171$ & 0.0586 & 0.948 \\
$S_L$             & 0.80 & $0.0166$  & 0.2117 & 0.984 & $0.0011$  & 0.1904 & 0.990 \\
$S_U$             & 1.20 & $0.1942$  & 0.3069 & 0.952 & $0.1051$  & 0.2137 & 0.952 \\
$\eta$            & 1.20 & $0.0032$  & 0.0290 & 0.960 & $0.0032$  & 0.0221 & 0.944 \\
$\lambda^{(0)*}$ & 0.50 & $0.1859$  & 0.2435 & 0.812 & $0.1093$  & 0.1676 & 0.848 \\
$\lambda^{(1)*}$ & 1.10 & $0.2404$  & 0.4664 & 0.966 & $0.1167$  & 0.3096 & 0.970 \\ [1.2ex]
$d^\dagger$ & 1 & \multicolumn{3}{c}{84.6\%}
                & \multicolumn{3}{c}{94.0\%} \\
\bottomrule
\end{tabular}
\begin{tablenotes}[flushleft]
\footnotesize
\item[] \textit{Notes.} Bias and RMSE use posterior means;
CP denotes coverage of 95\% credible intervals.
\item[$\dagger$] Percentage of replications in which the
posterior mode equals the true delay.
\end{tablenotes}
\end{threeparttable}
\end{table}

\subsection{Regime Switching}
\label{sec:simu_switch}

Table~\ref{tab:simu_switch} evaluates the estimated regime
paths in terms of switching frequency, regime duration,
classification accuracy, and coverage probability.
For each replication, we reconstruct the regime path
for every retained posterior draw using the observed data,
thresholds, and delay parameter, as described in
Section~\ref{sec:htarr_model}.

For data generated from HTARR with $n=2000$, the fitted
HTARR model provides a closer approximation to the true
switching frequency than TARR, although it tends to
estimate fewer switches than the true number.
The empirical coverage of the 95\% credible intervals
for the number of switches reaches 99.0\% under HTARR,
compared with only 0.6\% under TARR.
Despite similar classification accuracy, HTARR provides
a more accurate characterization of the switching frequency
and better accounts for its estimation uncertainty.
Moreover, increasing the sample size improves
classification accuracy under the correctly specified
HTARR model.

When fitting HTARR to data generated from TARR,
the estimated number of regime switches is substantially
lower than the true number, with low coverage and
reduced classification accuracy.
These results suggest that fewer regime switches alone
do not constitute evidence of hysteresis.
\begin{table}
\centering
\small
\singlespacing
\renewcommand{\arraystretch}{0.85}
\setlength{\tabcolsep}{8pt}
\setlength{\aboverulesep}{2.5pt}
\setlength{\belowrulesep}{2.5pt}
\begin{threeparttable}
\caption{\small Regime switching, classification accuracy, and
95\% credible interval coverage (500 replications).}
\label{tab:simu_switch}
\begin{tabular}{lcccccc}
\toprule
 & \multicolumn{2}{c}{Switches}
 & \multicolumn{2}{c}{Mean duration} & & \\
\cmidrule(lr){2-3}\cmidrule(lr){4-5}
  & Mean & Std. & Regime 0 & Regime 1 & Accuracy & Switch CP \\
\midrule
\multicolumn{7}{l}{\textit{HTARR data, $n=2000$}} \\
\quad True path & 498.3 & 29.5 & 5.43 & 2.56 & -- & -- \\
\quad HTARR fit & 437.7 & 72.1 & 6.76 & 3.35 & 0.887 & 0.990 \\
\quad TARR fit  & 625.3 & 50.8 & 4.43 & 2.00 & 0.892 & 0.006 \\
\addlinespace[3pt]
\multicolumn{7}{l}{\textit{HTARR data, $n=1000$}} \\
\quad True path & 255.6 & 21.9 & 5.16 & 2.60 & -- & -- \\
\quad HTARR fit & 206.4 & 37.4 & 7.31 & 3.77 & 0.833 & 0.968 \\
\addlinespace[3pt]
\multicolumn{7}{l}{\textit{TARR data, $n=2000$}} \\
\quad True path & 753.1 & 35.6 & 3.19 & 2.11 & -- & -- \\
\quad HTARR fit & 486.1 & 97.6 & 6.21 & 3.30 & 0.794 & 0.384 \\
\bottomrule
\end{tabular}
\begin{tablenotes}[flushleft]
\footnotesize
\item[] \textit{Notes.} Posterior means are averaged across
replications. Mean duration refers to completed regime spells;
accuracy is the proportion of correctly classified observations.
\end{tablenotes}
\end{threeparttable}
\end{table}

\subsection{Model Misspecification}
\label{model-misspecification}

In Case~I, we fit the HTARR model to 500 series generated
from the TARR model without hysteresis (Table~\ref{mis-case1}).
The posterior estimates of the regime-specific coefficients
and Weibull shape parameter are generally close to their
true values, and the reported posterior mode of the delay
equals the true value $d=1$. The averaged 95\% credible
interval endpoints for both $S_L$ and $S_U$ encompass
the true threshold $r=0.87$.
Despite the absence of hysteresis, the estimated band width
$S_U-S_L$ averages $0.4692$, which is comparable to
$0.5040$ under correct model specification with $n=2000$.
Since the prior in \eqref{eq:thv_prior} enforces $S_L<S_U$,
a positive estimated band width may arise even when
the underlying process exhibits no hysteresis.
Therefore, a positive estimated band width alone does
not constitute evidence of hysteresis.

In Case~II, we fit the TARR model to the hysteretic series
of Table~\ref{tab:simu12} with $n=2000$
(Table~\ref{mis-case2}). The posterior estimates of the
regime-specific coefficients and Weibull shape parameter
are generally close to their true values, although
$\alpha_0^{(1)}$ exhibits an upward bias.
The estimated single threshold of $1.0776$ lies within
the true hysteresis band $(0.80,1.20]$, suggesting that
TARR approximates the two distinct thresholds with a
single threshold. As shown in Table~\ref{tab:simu_switch},
this specification substantially overestimates the
number of regime switches.

The two cases provide useful insights into the
interpretation of empirical HTARR estimates.
While a positive estimated band width alone does not
establish the presence of hysteresis, posterior
uncertainty about the thresholds provides additional
diagnostic information. Under correct model specification
with $n=2000$, the average posterior standard deviations
of $S_L$ and $S_U$ are $0.2970$ and $0.2060$, respectively,
compared with $0.3554$ and $0.3459$ in Case~I.
The absence of hysteresis is associated with greater
posterior uncertainty, particularly for the upper
threshold. These simulation results provide reference
points for interpreting the empirical estimates in
Section~\ref{sec:emp_estimation}.

\begin{table}[htbp]
\centering
\footnotesize
\renewcommand{\arraystretch}{0.8}
\setlength{\tabcolsep}{12pt}
\begin{threeparttable}
\caption{Case I: HTARR fitted to TARR data ($n=2000$, 500 replications).}
\label{mis-case1}
\begin{tabular}{lccccc}
\toprule
Parameter & True & Mean & Median & Std. & 95\% CI \\
\midrule
$\alpha_{0}^{(0)}$ & 0.05 & 0.0547 & 0.0531 & 0.0166 & (0.0270, 0.0911) \\
$\alpha_{1}^{(0)}$ & 0.10 & 0.1356 & 0.1364 & 0.0399 & (0.0612, 0.2092) \\
$\beta_{1}^{(0)}$  & 0.80 & 0.7769 & 0.7785 & 0.0328 & (0.7084, 0.8363) \\
$\alpha_{0}^{(1)}$ & 0.11 & 0.1113 & 0.1125 & 0.0435 & (0.0282, 0.1851) \\
$\alpha_{1}^{(1)}$ & 0.19 & 0.1954 & 0.1948 & 0.0409 & (0.1178, 0.2774) \\
$\beta_{1}^{(1)}$  & 0.71 & 0.7014 & 0.7041 & 0.0579 & (0.5804, 0.8060) \\
$r$               & 0.87 & --     & --     & --     & -- \\
$S_L$             & --   & 0.7957 & 0.7575 & 0.3554 & (0.2385, 1.5710) \\
$S_U$             & --   & 1.2649 & 1.2398 & 0.3459 & (0.6877, 1.9039) \\
$\eta$            & 1.20 & 1.1991 & 1.1990 & 0.0210 & (1.1582, 1.2405) \\
$\lambda^{(0)*}$ & 0.50 & 0.7592 & 0.7153 & 0.2280 & (0.4538, 1.3138) \\
$\lambda^{(1)*}$ & 1.10 & 1.1225 & 1.1049 & 0.3714 & (0.4416, 1.9413) \\
$d^\dagger$       & 1    & 1      & --     & --     & -- \\
\bottomrule
\end{tabular}
\begin{tablenotes}[flushleft]
\footnotesize
\item[] Posterior summaries are averaged across replications.
CI denotes credible interval.
\item[$\dagger$] Posterior mode.
\end{tablenotes}
\end{threeparttable}
\end{table}

\begin{table}[htbp]
\centering
\footnotesize
\renewcommand{\arraystretch}{0.85}
\setlength{\tabcolsep}{13pt}
\begin{threeparttable}
\caption{Case II: TARR fitted to HTARR data ($n=2000$, 500 replications).}
\label{mis-case2}
\begin{tabular}{lccccc}
\toprule
Parameter & True & Mean & Median & Std. & 95\% CI \\
\midrule
$\alpha_{0}^{(0)}$ & 0.05 & 0.0529 & 0.0523 & 0.0139 & (0.0275, 0.0819) \\
$\alpha_{1}^{(0)}$ & 0.10 & 0.1075 & 0.1073 & 0.0342 & (0.0424, 0.1750) \\
$\beta_{1}^{(0)}$  & 0.80 & 0.7921 & 0.7934 & 0.0268 & (0.7354, 0.8411) \\
$\alpha_{0}^{(1)}$ & 0.11 & 0.1353 & 0.1339 & 0.0575 & (0.0324, 0.2452) \\
$\alpha_{1}^{(1)}$ & 0.19 & 0.2020 & 0.2011 & 0.0399 & (0.1266, 0.2826) \\
$\beta_{1}^{(1)}$  & 0.71 & 0.6889 & 0.6914 & 0.0545 & (0.5756, 0.7889) \\
$r$               & --   & 1.0776 & 1.1048 & 0.1304 & (0.7665, 1.2390) \\
$S_L$             & 0.80 & --     & --     & --     & -- \\
$S_U$             & 1.20 & --     & --     & --     & -- \\
$\eta$            & 1.20 & 1.2028 & 1.2028 & 0.0211 & (1.1619, 1.2444) \\
$\lambda^{(0)*}$ & 0.50 & 0.6000 & 0.5406 & 0.3204 & (0.4076, 1.1775) \\
$\lambda^{(1)*}$ & 1.10 & 1.2850 & 1.2436 & 0.6090 & (0.4482, 2.3711) \\
$d^\dagger$       & 1    & 1      & --     & --     & -- \\
\bottomrule
\end{tabular}
\begin{tablenotes}[flushleft]
\footnotesize
\item[] Posterior summaries are averaged across replications.
CI denotes credible interval.
\item[$\dagger$] Posterior mode.
\end{tablenotes}
\end{threeparttable}
\end{table}
\section{Empirical Analysis}
\label{sec:empirical_analysis}
We investigate the empirical performance of HTARR using
the daily price ranges of the S\&P~500 and TAIEX indices,
focusing on regime-dependent dynamics and out-of-sample
forecasting performance.

\subsection{Data Description}
\label{sec:emp_data}

Let $H_t$ and $L_t$ denote the intraday high and low prices
on trading day $t$. We define the daily logarithmic price
range as $R_t=100(\log H_t-\log L_t)$, expressed in
percentage points. The data come from Yahoo Finance and
cover January 3, 2012, to December 31, 2025.

The estimation period ends in December 2024, with the
2025 observations reserved for out-of-sample evaluation.
For the S\&P~500, the estimation and evaluation samples
contain $3{,}270$ and $250$ trading days, respectively,
while the corresponding numbers for the TAIEX are
$3{,}168$ and $243$.
Table~\ref{tab:data} reports descriptive statistics for
the full sample and both subperiods.

Both range series exhibit substantial right skewness
and high kurtosis, highlighting the importance of
accommodating asymmetric and heavy-tailed behavior.
The TAIEX range exhibits lower dispersion but higher
kurtosis than the S\&P~500 range.
Moreover, the Ljung-Box test statistics at lag 20,
denoted by $Q(20)$, are $12{,}380$ and $4{,}028$ for
the S\&P~500 and TAIEX full samples, respectively.
Both statistics strongly reject the null hypothesis
of no autocorrelation up to lag 20, supporting the
use of dynamic models for daily price ranges. Both markets exhibit higher mean ranges and greater
variability during the evaluation period than during
the estimation period. These changes provide a useful
setting for assessing the forecasting performance of
the proposed model under different market conditions.

\begin{table}[htbp]
\small
\setlength{\tabcolsep}{4pt}
\centering
\begin{threeparttable}
\caption{Descriptive statistics of the daily S\&P~500 and
TAIEX price ranges}
\label{tab:data}
\begin{tabular}{lrrrrrrrrrr}
\toprule
Sample & $n$ & Mean & Std. & Min & $Q_{1}$ & Median
& $Q_{3}$ & Max & Skew. & Kurt. \\
\midrule
\multicolumn{11}{l}{\textit{S\&P 500}} \\
Full sample & 3,520 & 1.068 & 0.779 & 0.146 & 0.579
& 0.868 & 1.309 & 10.228 & 3.24 & 22.6 \\
In-sample & 3,270 & 1.061 & 0.755 & 0.146 & 0.574
& 0.864 & 1.305 & 8.421 & 2.82 & 17.2 \\
Out-of-sample & 250 & 1.164 & 1.047 & 0.265 & 0.634
& 0.900 & 1.351 & 10.228 & 4.90 & 35.8 \\
\addlinespace[2pt]
\multicolumn{11}{l}{\textit{TAIEX}} \\
Full sample & 3,411 & 0.971 & 0.584 & 0.242 & 0.617
& 0.841 & 1.160 & 8.754 & 3.74 & 29.6 \\
In-sample & 3,168 & 0.954 & 0.567 & 0.242 & 0.607
& 0.824 & 1.139 & 8.754 & 3.72 & 30.7 \\
Out-of-sample & 243 & 1.198 & 0.729 & 0.442 & 0.807
& 1.027 & 1.353 & 5.969 & 3.71 & 21.1 \\
\bottomrule
\end{tabular}
\end{threeparttable}
\end{table}
\subsection{Linear Benchmark and Structural-Break Diagnostics}
\label{sec:benchmarks}

To assess the contribution of the proposed model, we consider a linear
CARR model as a benchmark. The CARR
model adopts the multiplicative conditional mean structure originally
developed for the ACD model and applies it to positive-valued price
ranges. This benchmark allows us to examine whether a constant-parameter
linear specification adequately captures the range dynamics before
introducing the hysteretic threshold mechanism.

Let $R_t>0$ denote the price range at time $t$. The linear CARR$(1,1)$
model is specified as
\begin{equation}
\begin{aligned}
R_t &= \lambda_t\varepsilon_t,\\
\lambda_t &= \omega+\alpha_1R_{t-1}
+\beta_1\lambda_{t-1},\\
\varepsilon_t
&\overset{\mathrm{i.i.d.}}{\sim}
\operatorname{Weibull}\left(
\eta,
\frac{1}{\Gamma(1+1/\eta)}
\right),
\quad \eta>0,
\end{aligned}
\label{eq:linear_carr11_3.4}
\end{equation}
where the Weibull scale parameter ensures that
$E(\varepsilon_t)=1$. Consequently,
$E(R_t\mid\mathcal{F}_{t-1})=\lambda_t$. We impose
$\omega>0$, $\alpha_1\geq0$, $\beta_1\geq0$, and
$\alpha_1+\beta_1<1$ to ensure positivity and stability.

After estimating the model, we compute the multiplicative residuals as
\begin{equation}
\widehat{\varepsilon}_t
=
\frac{R_t}{\widehat{\lambda}_t}.
\end{equation}
Under correct model specification, the multiplicative
residuals $\widehat{\varepsilon}_t$ should fluctuate around
one. We therefore define the centered residuals as
$u_t=\widehat{\varepsilon}_t-1$ and employ a cumulative
sum (CUSUM) test to assess structural instability.
The standardized CUSUM process is
\begin{equation}
C(\tau)=\frac{1}{\widehat{\sigma}_u\sqrt{T}}
\sum_{t=1}^{\lfloor T\tau\rfloor}(u_t-\bar{u}),
\quad \tau\in[0,1],
\label{eq:cusum}
\end{equation}
where $\bar{u}$ and $\widehat{\sigma}_u$ denote the
sample mean and estimated standard deviation of the
centered residuals, respectively, and $T$ is the
sample size.
Centering the residuals at their estimated mean leads to
a Brownian bridge limit for $C(\tau)$ under parameter
constancy \citep{ploberger1992cusum}. We then apply a
multiple-break procedure to $u_t$ using the mean-shift
model $u_t=\mu_j+e_t$ for $T_{j-1}<t\leq T_j$,
$j=1,\ldots,m+1$. We estimate the break locations by globally
minimizing the residual sum of squares (RSS) over all
partitions with a minimum segment length of $10\%$ of the
sample \citep{bai1998estimating,bai2003computation}, and
select the number of breaks using the Bayesian information
criterion,
\begin{equation}
\mathrm{BIC}(m)=T\log\left\{\mathrm{RSS}(m)/T\right\}+(2m+1)\log T,
\label{eq:bic_breaks}
\end{equation}
where $2m+1$ counts the $m+1$ segment means and the $m$ break dates. The estimated break dates identify subperiods in which the
constant-parameter CARR$(1,1)$ specification may be inadequate.

The residual-based CUSUM analysis serves as a diagnostic, whereas the
multiple-break procedure estimates the break locations. We then use the
BIC-selected subsamples to construct a structural-break benchmark, the segmented CARR (SEGCARR) model, which re-estimates
the linear CARR$(1,1)$ model on the observations after the last selected break. This benchmark captures
instability through data-determined sample partitions while
retaining linear dynamics within each segment.

In contrast, the proposed Bayesian HTARR model determines regime
transitions endogenously through distinct entry and exit thresholds and
allows range persistence to vary across regimes. Comparing the segmented
linear CARR benchmark with the HTARR model therefore reveals whether the
hysteretic threshold mechanism provides additional explanatory and
forecasting gains beyond a conventional structural-break adjustment.
The regime sequence implied by the HTARR model can therefore be compared directly with the break segments, and the comparison with the TARR model isolates the contribution of the hysteresis band to the persistence of the regimes.

\subsection{Competing Specifications}
\label{sec:competing_models}

The empirical comparison places the
HTARR model alongside three alternatives. All four share the multiplicative
structure $R_t=\lambda_t\varepsilon_t$ with Weibull innovations scaled so that
$\mathrm{E}(\varepsilon_t)=1$, and all four use the same regime-specific
conditional mean
\begin{equation}
\lambda_t
=
\alpha_0^{(S_t)}
+
\alpha_1^{(S_t)}R_{t-1}
+
\beta_1^{(S_t)}\lambda_{t-1}.
\label{eq:common_mean}
\end{equation}
They differ only in the rule that generates the state variable $S_t$, which
isolates the contribution of the hysteretic mechanism.

\paragraph{CARR.} The linear benchmark \eqref{eq:linear_carr11_3.4} sets $S_t\equiv0$.

\paragraph{SEGCARR.}
The segmented CARR model serves as the structural-break benchmark. At each forecast origin the CARR$(1,1)$ model is estimated on the current estimation window, and the break search described in Section~\ref{sec:benchmarks} is applied to its centered residuals, with a minimum segment length of $10\%$ of the window and at most five breaks. The number of breaks is selected by \eqref{eq:bic_breaks}. The CARR$(1,1)$ model is then re-estimated, with the same priors and sampler, on the observations after the last selected break; only this final segment is used for forecasting. When no break is selected, SEGCARR coincides with CARR. The break dates use no information beyond the forecast origin. Because the search targets shifts in the mean of the centered residuals, a change in the dynamics that leaves this mean unchanged goes undetected. SEGCARR is the standard response to the instability documented below in Section~\ref{sec:emp_cusum}: it discards the data before the most recent break, whereas the threshold models retain the entire sample and allow an earlier state to recur. It is not a special case of \eqref{eq:common_mean}, since its regimes are defined by calendar time rather than by the threshold variable. At the first forecast origin the estimation window coincides with the estimation sample, so SEGCARR is estimated on the $1{,}762$ S\&P~500 observations after 2017-12-28 and coincides with CARR for the TAIEX.

\paragraph{TARR.}
The threshold specification of \citet{chen2008volatility} switches regime as
soon as the threshold variable crosses a single constant threshold $r$,
\begin{equation}
S_t
=
\begin{cases}
0, & \text{if } z_{t-d}\leq r,\\
1, & \text{if } z_{t-d}>r,
\end{cases}
\label{eq:tarr_state}
\end{equation}
where $z_{t-d}$ and $d$ are the threshold variable and the delay parameter of
\eqref{eq:htarr11}. Comparing \eqref{eq:tarr_state} with the state equation of
the HTARR model makes the relationship between the two explicit: TARR is the
limiting case of HTARR in which the hysteresis zone collapses, $S_L=S_U=r$.
Every transition is then immediate and the state carries no memory of its own,
so the difference between the two models in the empirical results is
attributable to the hysteresis zone alone.

\paragraph{CoTARR.}
A constant threshold assumes that the level separating a low-range from a
high-range regime is the same in 2012 as in 2025. \citet{motegi2024conditional}
argue that market participants judge current conditions relative to the recent
past rather than against a fixed cut-off, and propose the Conditional Threshold
Autoregression (CoTAR), in which the threshold is an empirical quantile of the
recent history of the threshold variable. We transplant that idea into the
range framework and refer to the result as the CoTARR model. Let
\begin{equation}
\mu_t(c)
=
\text{the } \lceil mc\rceil\text{-th smallest element of }
\left\{z_t,z_{t-1},\ldots,z_{t-m+1}\right\},
\label{eq:cotar_threshold}
\end{equation}
where $m$ is the size of the local memory, fixed by the researcher, and
$c\in\{1/m,2/m,\ldots,1\}$ is the percentile that defines the cut-off. The
state variable is then
\begin{equation}
S_t
=
\begin{cases}
0, & \text{if } z_{t-d}\leq \mu_{t-d-1}(c),\\
1, & \text{if } z_{t-d}> \mu_{t-d-1}(c),
\end{cases}
\label{eq:cotarr_state}
\end{equation}
so that the comparison uses the quantile of the $m$ observations
preceding the threshold variable itself. The threshold
$\mu_{t-d-1}(c)$ depends solely on the observed history,
eliminating the need to estimate a separate threshold parameter.
The delay parameter $d$ remains unknown and is sampled jointly
with the dynamic coefficients, as in the TARR and HTARR models.

\citet{motegi2024conditional} fix the memory size $m$ (12 months in their
application to monthly data) and estimate the delay $d$ and the percentile
$c$ jointly by profiling least squares over a grid, retaining only values of
$c$ for which each regime contains at least $15\%$ of the sample. We use the
self-exciting version, $z_t=R_t$, but adopt a simplified specification in
which both $m$ and $c$ are fixed, with $m=12$ trading days and $c=3/4$, so
that the threshold of period $t$ is the ninth smallest of the twelve ranges
preceding $z_{t-d}$; only the delay $d$ is sampled, together with the
dynamic coefficients. Regime~0 thus collects the days on which the range does
 not exceed the 75th percentile of the twelve preceding ranges, and regime~1
 the days on which it is unusually large by recent standards.
Fixing $c$ keeps this benchmark free of threshold parameters and
isolates the effect of a time-varying regime boundary from that of
estimating the boundary. As a safeguard against a degenerate partition,
the percentile is moved to the nearest admissible value whenever $c=3/4$
would leave either regime with less than $30\%$ of the estimation sample.
Because $c$ is not estimated, CoTARR as specified here is a restricted
version of CoTAR, and its results may understate the performance
attainable with an estimated percentile.

The CoTARR model serves as a challenging benchmark, as it
allows the boundary between the two regimes to evolve over
time without introducing hysteresis. Its regime at time $t$
depends solely on the position of $z_{t-d}$ relative to a
data-driven threshold, independently of the previous regime
$S_{t-1}$. The comparison with CoTARR helps distinguish
the benefits of a time-varying regime boundary from those
of path-dependent regime transitions, the defining feature
of the HTARR model.

\subsection{Structural Instability in the Linear Benchmark}
\label{sec:emp_cusum}

\begin{figure}
    \centering
    \includegraphics[width=1.0\textwidth]{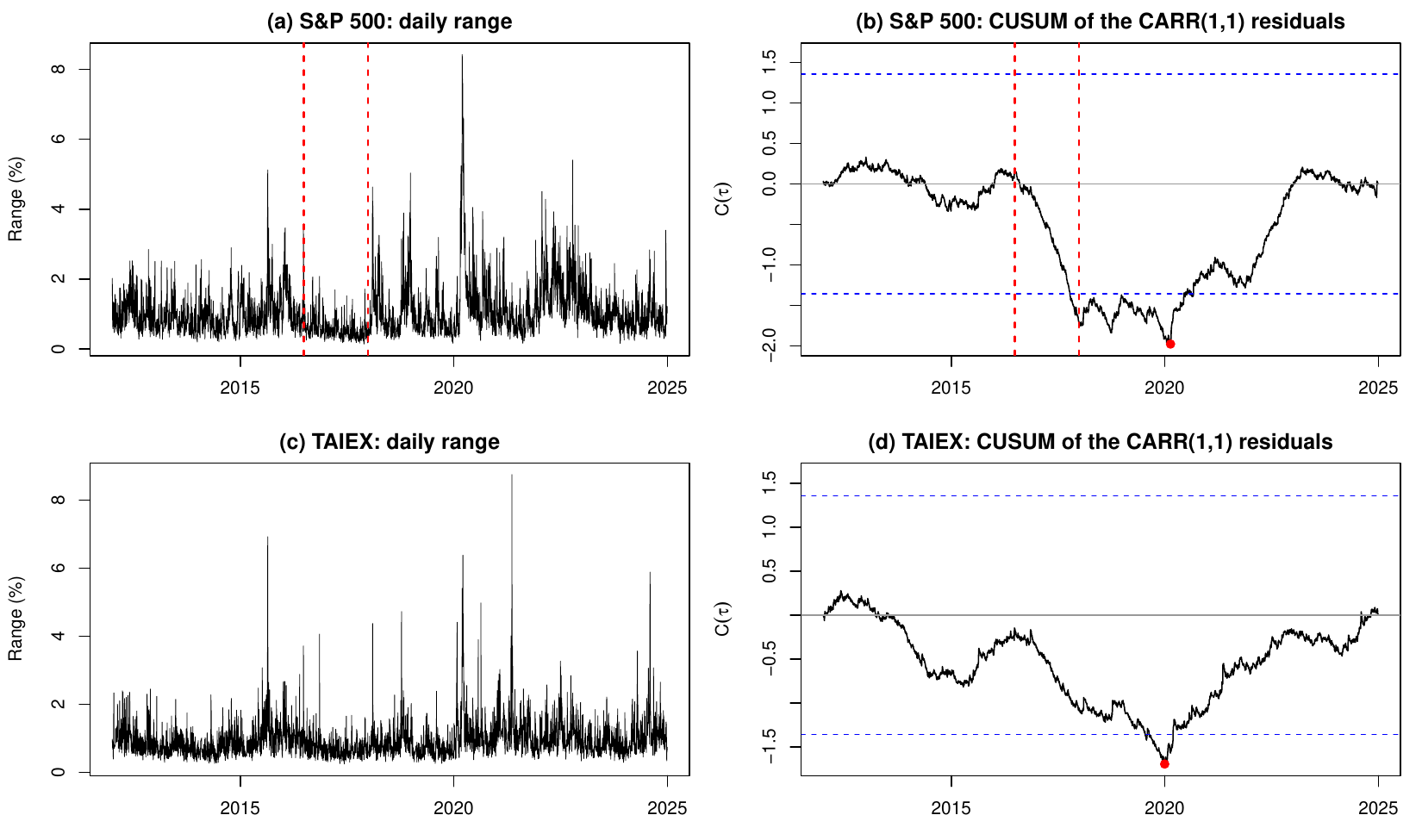}
\caption{Daily price range and CUSUM process \eqref{eq:cusum} of the centered residuals from the Weibull CARR$(1,1)$ model, estimation sample 2012--2024: (a)--(b) S\&P 500; (c)--(d) TAIEX. Horizontal dashed lines mark the 5\% boundaries $\pm 1.358$, the dot marks the supremum of $|C(\tau)|$, and vertical dashed lines mark the BIC break dates of Table~\ref{tab:breaks} (none is selected for the TAIEX).}
\label{fig:cusum_carr}
\end{figure}

All diagnostics in this subsection use the estimation sample
(2012--2024) and the procedures of Section~\ref{sec:benchmarks}.
Figure~\ref{fig:cusum_carr} presents the CUSUM process
of the centered multiplicative residuals from the Weibull
CARR$(1,1)$ model for both markets. For the S\&P 500,
the process crosses the lower critical boundary and remains
outside the confidence band for an extended period.
The supremum of $|C(\tau)|$ in \eqref{eq:cusum} reaches
$1.978$ on February 19, 2020, exceeding the 5\% critical
value of $1.358$ and providing evidence of structural
instability. To identify the number and locations of
structural breaks, we employ a multiple-break procedure
with BIC-based model selection.

To complement the Bayesian analysis, we examine
residual stability and potential structural breaks
in the benchmark CARR model.
Table~\ref{tab:breaks} reports the residual sum of
squares and the BIC defined in Eq.~\eqref{eq:bic_breaks}
for $m=0,\ldots,3$ breaks.
For the S\&P~500, BIC selects two breaks, dated
June 27, 2016, and December 28, 2017.
At the first forecast origin, SEGCARR uses only
observations after the most recent break.
For the TAIEX, BIC selects no breaks, and SEGCARR
reduces to the CARR model at the first forecast origin.

The results suggest different patterns of structural
change across the two markets. However, the absence of detected structural breaks
does not rule out nonlinear dynamics or recurrent regime switching.
This distinction motivates the comparison of SEGCARR
with threshold-based models.
\begin{table}[htbp]
\centering
\small
\begin{threeparttable}
\caption{Multiple mean-shift breaks in the centered CARR$(1,1)$ residuals}
\label{tab:breaks}
\begin{tabular}{llrrl}
\toprule
Sample & $m$ & RSS & BIC & Break dates \\
\midrule
\multicolumn{5}{l}{\textit{S\&P 500, 2012--2024 ($n=3{,}270$)}} \\
& 0 & 737.56 & $-4861.60$ & -- \\
& 1 & 733.79 & $-4862.17$ & 2020-02-19 \\
& 2 & 729.09 & $\mathbf{-4867.00}$ & 2016-06-27, 2017-12-28 \\
& 3 & 727.91 & $-4856.09$ & 2016-06-27, 2017-12-28, 2020-02-19 \\
\multicolumn{5}{l}{\textit{TAIEX, 2012--2024 ($n=3{,}168$)}} \\
& 0 & 701.95 & $\mathbf{-4766.10}$ & -- \\
& 1 & 699.25 & $-4762.17$ & 2019-12-31 \\
& 2 & 697.82 & $-4752.53$ & 2020-01-20, 2021-05-18 \\
& 3 & 696.74 & $-4741.35$ & 2016-11-09, 2020-01-20, 2021-05-18 \\
\bottomrule
\end{tabular}
\begin{tablenotes}\footnotesize
\item \textit{Notes.} Mean-shift model $u_t=\mu_j+e_t$ estimated by global minimization of the residual sum of squares \citep{bai1998estimating,bai2003computation}, minimum segment length $10\%$ of the sample. $\mathrm{BIC}=n\log(\mathrm{RSS}/n)+(2m+1)\log n$; the minimum in each sample is in bold. A break date is the last observation of the segment that ends there.
\end{tablenotes}
\end{threeparttable}
\end{table}

The segments reveal the nature of the instability.
Table~\ref{tab:regimes_segments} shows that the mean
residual is close to zero in the first and third
segments, $0.0026$ and $0.0249$, respectively, but
equals $-0.1394$ in the eighteen months between the
two breaks. During this period, the calmest in the sample with an
average range of $0.579$ compared with $0.996$ and
$1.207$ in the other two segments, the constant-parameter
CARR model overpredicts the range by about $14\%$,
suggesting its inadequacy in capturing the range
dynamics in Segment 2.

Table~\ref{tab:regimes_segments} also compares regime
assignments and switching behavior across the three
threshold models. HTARR exhibits fewer regime switches
than TARR and CoTARR in every segment, indicating
greater regime persistence. Both HTARR and TARR assign
relatively few observations in Segment 2 to regime 1
(the upper regime).
For the TAIEX, the CUSUM statistic of the CARR
residuals over the estimation sample is 1.696,
exceeding the 5\% critical value, with its maximum
occurring on December 31, 2019
(Figure~\ref{fig:cusum_carr}(d)).
However, the BIC selects no mean shift
(Table~\ref{tab:breaks}).

\begin{table}[htbp]
\centering
\footnotesize
\setlength{\tabcolsep}{2.7pt}
\begin{threeparttable}
\caption{BIC segments of the CARR residuals and the regimes of the threshold models, S\&P~500 estimation sample}
\label{tab:regimes_segments}
\begin{tabular}{clrrrcccrrr}
\toprule
 & & & & & \multicolumn{3}{c}{Share of days in regime 1} & \multicolumn{3}{c}{Regime switches} \\
\cmidrule(lr){6-8}\cmidrule(lr){9-11}
Segment & Period & $n$ & $\bar R$ & $\bar u$ & HTARR & TARR & CoTARR & HTARR & TARR & CoTARR \\
\midrule
1 & 2012-01-03 - 2016-06-27 & 1,128 & 0.996 & $0.0026$ & 0.434 & 0.388 & 0.317 & 234 & 392 & 459 \\
2 & 2016-06-28 - 2017-12-28 & 380 & 0.579 & $-0.1394$ & 0.103 & 0.089 & 0.295 & 36 & 50 & 139 \\
3 & 2017-12-29 - 2024-12-31 & 1,762 & 1.207 & $0.0249$ & 0.524 & 0.470 & 0.310 & 252 & 488 & 598 \\
\midrule
\multicolumn{2}{l}{Estimation sample} & 3,270 & 1.061 & $-0.0019$ & 0.444 & 0.398 & 0.311 & 522 & 930 & 1,196 \\
\bottomrule
\end{tabular}
\begin{tablenotes}\footnotesize
\item \textit{Notes.} Segments are those selected by the BIC in Table~\ref{tab:breaks} for 2012--2024. $\bar u$ is the mean of the centered CARR$(1,1)$ residuals $u_t$. Regime sequences are evaluated at the posterior means of the thresholds in the first estimation window ($S_L=0.7844$, $S_U=1.1569$ for HTARR; $r=1.0117$ for TARR) and at the posterior mode of the delay ($d=3$ for HTARR and TARR, $d=1$ for CoTARR). The ordering across segments is unchanged when the thresholds are evaluated at their posterior medians.
\end{tablenotes}
\end{threeparttable}
\end{table}

\subsection{Estimation Results}
\label{sec:emp_estimation}

We estimate the four models within a Bayesian framework
and re-estimate each model at every forecast origin
using a rolling window approach. For each estimation, we retain $12{,}000$ posterior
draws after discarding the first $8{,}000$ MCMC
iterations as burn-in.
Table~\ref{tab:posterior} reports the posterior summaries
for the initial in-sample period of the S\&P~500,
covering January 3, 2012, to December 31, 2024.
For both TARR and HTARR, the posterior mean of
$\alpha_0^{(j)}$ is higher in regime~1, whereas that of
$\alpha_1^{(j)}+\beta_1^{(j)}$ is higher in regime~0,
indicating a larger intercept in the upper regime
and greater persistence in the lower regime.
The posterior summaries of the Weibull shape parameter
$\eta$ are similar across all four models.

The posterior means of the lower and upper HTARR
thresholds are $(0.7844, 1.1569)$, respectively,
while the TARR threshold estimate of $1.0117$
lies within the estimated hysteresis band.
Compared with the S\&P~500, the TAIEX exhibits considerably
lower posterior uncertainty about the hysteresis
thresholds and a more pronounced difference in
regime-specific persistence.
For the TAIEX, the posterior probability that
$\alpha_1^{(1)}+\beta_1^{(1)} <
\alpha_1^{(0)}+\beta_1^{(0)}$ is close to one,
providing strong evidence of lower persistence
in the upper regime.
These findings provide stronger empirical support
for hysteretic thresholds and regime-specific dynamics
in the TAIEX.

\begin{table}[htbp]
\centering
\caption{Posterior summaries for the competing range models, S\&P~500}
\label{tab:posterior}
\small
\renewcommand{\arraystretch}{0.9}
\setlength{\tabcolsep}{9pt}

\begin{threeparttable}
\begin{tabular}{lcccc}
\toprule
Parameter
& CARR
& TARR
& CoTARR
& HTARR \\
\midrule

\multicolumn{5}{l}{\textit{Regime 0}} \\[2pt]

$\alpha_0^{(0)}$
& $0.0827\;(0.0098)$
& $0.0652\;(0.0216)$
& $0.1062\;(0.0145)$
& $0.0763\;(0.0294)$ \\

$\alpha_1^{(0)}$
& $0.3135\;(0.0179)$
& $0.2996\;(0.0440)$
& $0.4310\;(0.0342)$
& $0.2762\;(0.0468)$ \\

$\beta_1^{(0)}$
& $0.6059\;(0.0236)$
& $0.6468\;(0.0620)$
& $0.5027\;(0.0339)$
& $0.6500\;(0.0764)$ \\[3pt]

\multicolumn{5}{l}{\textit{Regime 1}} \\[2pt]

$\alpha_0^{(1)}$
& --
& $0.0738\;(0.0371)$
& $0.0619\;(0.0284)$
& $0.1066\;(0.0533)$ \\

$\alpha_1^{(1)}$
& --
& $0.3402\;(0.0387)$
& $0.3517\;(0.0318)$
& $0.3344\;(0.0415)$ \\

$\beta_1^{(1)}$
& --
& $0.5811\;(0.0480)$
& $0.5434\;(0.0567)$
& $0.5719\;(0.0433)$ \\[3pt]

\multicolumn{5}{l}{\textit{Threshold structure}} \\[2pt]

$r$
& --
& $1.0117\;(0.3872)$
& --
& -- \\

$S_L$
& --
& --
& --
& $0.7844\;(0.2722)$ \\

$S_U$
& --
& --
& --
& $1.1569\;(0.3786)$ \\

$d$
& --
& $3$
& --
& $3$ \\[3pt]

\multicolumn{5}{l}{\textit{Innovation distribution}} \\[2pt]

$\eta$
& $2.1997\;(0.0267)$
& $2.2024\;(0.0269)$
& $2.2087\;(0.0269)$
& $2.2053\;(0.0267)$ \\

\bottomrule
\end{tabular}

\begin{tablenotes}[flushleft]
\footnotesize
\item Notes: Posterior means are reported with posterior standard deviations in parentheses.
A dash indicates that the parameter does not apply to the corresponding model. For CARR, $\alpha_0^{(0)}$, $\alpha_1^{(0)}$ and $\beta_1^{(0)}$ denote $\omega$, $\alpha_1$ and $\beta_1$ in \eqref{eq:linear_carr11_3.4}.
\end{tablenotes}
\end{threeparttable}
\end{table}

\begin{table}[htbp]
\centering
\small
\renewcommand{\arraystretch}{0.9}
\setlength{\tabcolsep}{8pt}
\begin{threeparttable}
\caption{In-sample diagnostics for the first estimation window (2012-2024)}
\label{tab:insample}
\begin{tabular}{lcccc}
\toprule
 & CARR & TARR & CoTARR & HTARR \\
\midrule
\multicolumn{5}{l}{\textit{S\&P 500}} \\
\quad $\bar{D}$  & 3714.25 & 3708.32 & 3688.61 & 3705.81 \\
\quad $p_V$      & 4.17 & 14.94 & 6.68 & 25.55 \\
\quad DIC        & 3718.43 & 3723.26 & \textbf{3695.29} & 3731.36 \\
\quad $\Pr(\rho_1<\rho_0)$ & -- & 0.784 & 0.817 & 0.718 \\
\quad $\Pr(d=1)$ & -- & 0.310 & 1.000 & 0.340 \\
\quad $\Pr(d=2)$ & -- & 0.180 & 0.000 & 0.169 \\
\quad $\Pr(d=3)$ & -- & 0.510 & 0.000 & 0.492 \\
\quad $S_U-S_L$ (Mean) & -- & -- & -- & 0.3725 \\
\quad $S_U-S_L$ (95\% CI) & -- & -- & -- & (0.0274, 1.0341) \\
\addlinespace[3pt]
\multicolumn{5}{l}{\textit{TAIEX}} \\
\quad $\bar{D}$  & 3178.08 & 3144.65 & 3168.15 & 3111.81 \\
\quad $p_V$      & 4.66 & 11.52 & 6.75 & 11.77 \\
\quad DIC        & 3182.74 & 3156.17 & 3174.90 & \textbf{3123.58} \\
\quad $\Pr(\rho_1<\rho_0)$ & -- & 0.994 & 0.312 & 1.000 \\
\quad $\Pr(d=1)$ & -- & 0.000 & 0.970 & 0.000 \\
\quad $\Pr(d=2)$ & -- & 0.889 & 0.029 & 0.001 \\
\quad $\Pr(d=3)$ & -- & 0.111 & 0.001 & 0.999 \\
\quad $S_U-S_L$ (Mean) & -- & -- & -- & 0.6872 \\
\quad $S_U-S_L$ (95\% CI) & -- & -- & -- & (0.6312, 0.7744) \\
\bottomrule
\end{tabular}
\begin{tablenotes}[flushleft]
\footnotesize
\item[] \textit{Notes.}
$\bar{D}$ denotes the posterior mean deviance,
$p_V=\widehat{\mathrm{var}}(D)/2$, and
$\mathrm{DIC}=\bar{D}+p_V$.
$\rho_s=\alpha_1^{(s)}+\beta_1^{(s)}$ denotes
regime-specific persistence.
CI denotes credible interval.
The smallest DIC in each panel is in bold.
\end{tablenotes}
\end{threeparttable}
\end{table}

Table~\ref{tab:insample} compares the in-sample performance
of the four models and provides additional posterior
summaries of the regime-specific dynamics and threshold
structure. To avoid potential instability of the plug-in
deviance for threshold models, we compute the DIC
\citep{spiegelhalter2002bayesian} using the variance-based
effective number of parameters, $p_V$
\citep{gelman2013bayesian}.

For the S\&P~500, CoTARR achieves the lowest DIC.
Although HTARR yields a lower posterior mean deviance
than CARR and TARR, it has the largest complexity
penalty, resulting in a higher DIC.
For the TAIEX, HTARR achieves the lowest DIC, followed
by TARR.

The posterior summaries under HTARR further highlight
differences in regime dynamics between the two markets.
First, the posterior probability of lower persistence
in regime~1 is $0.718$ for the S\&P~500 and approximately
one for the TAIEX, indicating stronger evidence of
regime-specific persistence in the latter market.
Second, the 95\% credible interval for the hysteresis
band width is considerably narrower for the TAIEX,
indicating lower posterior uncertainty.
Third, the posterior distribution of the delay
parameter shows a stronger preference for $d=3$
in the TAIEX.
Taken together, the in-sample results provide stronger
empirical support for the hysteretic specification
in the TAIEX than in the S\&P~500.

\begin{figure}[htbp]
\centering
\includegraphics[width=\textwidth]{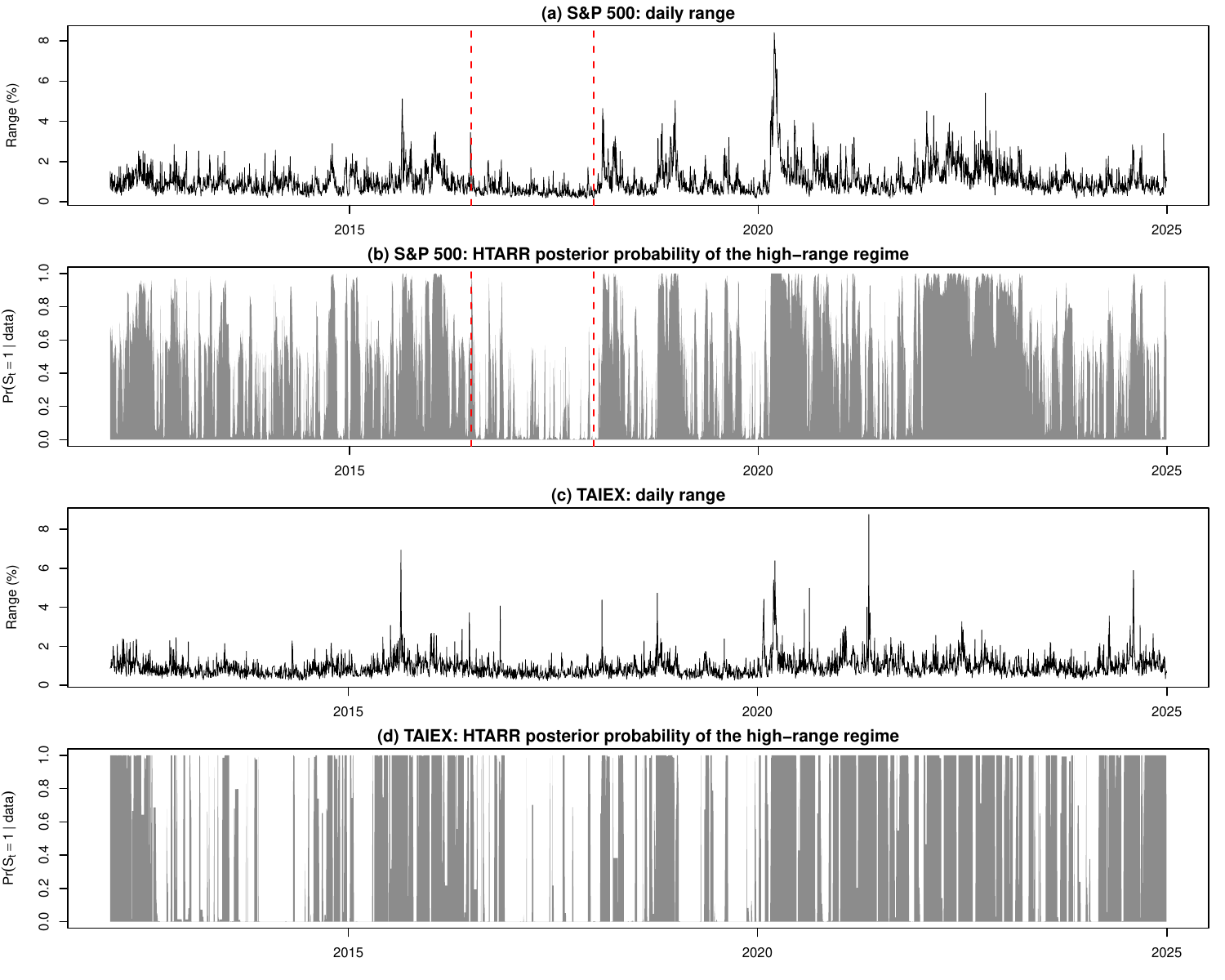}
\caption{Daily range and HTARR posterior probability of the high-range regime, first estimation window, 2012--2024. (a) S\&P 500 range; (b) S\&P 500,  $\Pr(S_t=1\mid\mathbf{R})$; (c) TAIEX range; (d) TAIEX, $\Pr(S_t=1\mid\mathbf{R})$. Dashed lines in (a) and (b) mark the BIC break dates of Table~\ref{tab:breaks}.}
\label{fig:emp_regime_prob}
\end{figure}

Table~\ref{tab:emp_switch} reports the posterior summaries
of regime switches and durations, while
Figure~\ref{fig:emp_regime_prob} displays the posterior
probability of the high-range regime over time.
For both markets, HTARR exhibits fewer regime switches
and longer regime durations than TARR and CoTARR.
The posterior probability that HTARR switches less often
than TARR is $0.883$ for the S\&P~500 and approximately
one for the TAIEX.

The difference is particularly evident for the TAIEX,
where the mean duration of the high-range regime under
HTARR is $13.95$ trading days, compared with only $1.67$
days under TARR. This suggests that HTARR captures more persistent
high-range periods.
Moreover, HTARR assigns $92\%$ of trading days to either regime with a posterior probability
exceeding $0.9$ for the TAIEX, compared with $47\%$
for the S\&P~500, indicating clearer regime classification for the TAIEX.
\begin{table}[htbp]
\centering
\footnotesize
\renewcommand{\arraystretch}{0.8}
\setlength{\tabcolsep}{8pt}
\begin{threeparttable}
\caption{Posterior regime switching and durations (2012--2024).}
\label{tab:emp_switch}
\begin{tabular}{lcccc}
\toprule
 & & \multicolumn{2}{c}{Mean duration} & \\
\cmidrule(lr){3-4}
Model & Switches & Regime 0 & Regime 1 & Regime 1 share \\
\midrule
\multicolumn{5}{l}{\textit{S\&P 500}} \\
HTARR  & 485.0        & 9.36          & 6.90         & 0.473 \\
       & (150, 895)   & (2.78, 31.38) & (2.22, 14.64) & \\
TARR   & 830.7        & 5.15          & 3.45         & 0.452 \\
       & (374, 984)   & (1.89, 15.17) & (1.81, 7.66)  & \\
CoTARR & 1195.0       & 3.75          & 1.70         & 0.312 \\
\addlinespace[3pt]
\multicolumn{5}{l}{\textit{TAIEX}} \\
HTARR  & 238.1        & 12.51         & 13.95        & 0.534 \\
       & (183, 281)   & (10.78, 15.60)& (11.35, 18.40)& \\
TARR   & 594.9        & 10.08         & 1.67         & 0.179 \\
       & (458, 1171)  & (2.13, 12.30) & (1.38, 3.22)  & \\
CoTARR & 1250.0       & 3.46          & 1.57         & 0.312 \\
\bottomrule
\end{tabular}
\begin{tablenotes}[flushleft]
\footnotesize
\item[] \textit{Notes.} Values in parentheses denote
95\% credible intervals (CIs). Regime durations are
measured in trading days for completed regime spells.
The regime path of CoTARR is deterministic conditional
on $d=1$.
\end{tablenotes}
\end{threeparttable}
\end{table}

\subsection{Out-of-Sample Design and Evaluation Criteria}
\label{sec:emp_design}

\subsubsection*{Forecast design}

We compare the five models at forecast horizons of
$h=1,5,$ and $22$ trading days using a rolling window
with a fixed length equal to that of the initial
in-sample period. The window advances by one trading
day, and the forecast evaluation period covers
January~2 to December~31, 2025.
For SEGCARR, we repeat the structural break search
at each forecast origin, allowing the break dates
and the length of the post-break estimation segment
to vary over time.
The $h$-step-ahead point forecast is the posterior mean of the conditional range,
\begin{equation}
\widehat{\lambda}_{t+h}
=
\mathrm{E}\left(\lambda_{t+h}\mid\mathcal{F}_t\right)
=
\int \lambda_{t+h}(\boldsymbol{\theta})\,
p(\boldsymbol{\theta}\mid\mathcal{F}_t)\,d\boldsymbol{\theta},
\quad h=1,5,22.
\label{eq:postmean_forecast}
\end{equation}
Posterior averaging, rather than relying on a single point
estimate, accounts for uncertainty in the threshold parameters
$(S_L,S_U)$, the delay $d$, and the resulting regime indicators
up to $S_{t+h}$.

\subsubsection*{Loss functions}

Write $e_{t+h}=R_{t+h}/\widehat{\lambda}_{t+h}$ for the standardized forecast
error, to distinguish it from the innovation $\varepsilon_t$, and let $n$ be the number of forecasts at a given horizon. We report three measures of
forecast accuracy,
\begin{align}
\text{RMSE}
&=\left\{\frac1n\sum_{t}\left(R_{t+h}-\widehat{\lambda}_{t+h}\right)^{2}\right\}^{1/2},
\label{eq:rmse}\\[2pt]
\text{MAD}
&=\frac1n\sum_{t}\left|R_{t+h}-\widehat{\lambda}_{t+h}\right|,
\label{eq:mad}\\[2pt]
\text{QLIKE}
&=\frac1n\sum_{t}\left(e_{t+h}-\log e_{t+h}-1\right).
\label{eq:qlike}
\end{align}
Root Mean Square Error (RMSE) and Mean Absolute Deviation (MAD) are expressed in percentage points of the range and are directly
comparable with the descriptive statistics in Table~\ref{tab:data}. Quasi-Likelihood (QLIKE) is
scale-free and asymmetric: $e-\log e-1$ grows linearly in $e$ as
$e\to\infty$ but only logarithmically as $e\to0$, so under-predicting the
range is penalized more heavily than over-predicting it by the same factor.
QLIKE is the standard companion to squared error in the volatility
forecasting literature; both losses belong to the class that ranks volatility forecasts consistently when the target is observed only through a noisy proxy \citep{patton2011volatility}.

\subsubsection*{Testing equal predictive accuracy}

Let $\ell_{t+h}^{(A)}$ and $\ell_{t+h}^{(B)}$ denote the per-period losses of two models, the squared error, the absolute error or the QLIKE loss, and $\delta_{t+h}=\ell_{t+h}^{(A)}-\ell_{t+h}^{(B)}$. The statistic of \citet{diebold1995comparing} is
\begin{equation}
\mathrm{DM}=\frac{\bar\delta}{\{\widehat{V}(\bar\delta)\}^{1/2}},\quad
\bar\delta=\frac1n\sum_{t}\delta_{t+h},\quad
\widehat{V}(\bar\delta)=\frac1n\left(\widehat{\gamma}_0+2\sum_{k=1}^{h-1}\widehat{\gamma}_k\right),
\label{eq:dm}
\end{equation}
where $\widehat{\gamma}_k$ denotes the lag-$k$ sample
autocovariance of $\delta_{t+h}$, with only
$\widehat{\gamma}_0$ entering at $h=1$.
We apply the small-sample correction of
\citet{harvey1997testing} at all horizons.
The test uses squared error, absolute error, and QLIKE
losses, whose sample means correspond to $\text{RMSE}^2$,
MAD, and QLIKE, respectively. A negative value of
\eqref{eq:dm} favors model $A$ over model $B$.
We use CARR$(1,1)$ as model $B$ throughout to assess
the predictive gains over the linear benchmark.

\paragraph{Posterior probability of a lower expected loss}

We complement the DM statistic with a posterior statement about the expected loss differential $\vartheta=\mathrm{E}(\delta_{t+h})$. Following the Bayesian bootstrap of \citet{rubin1981bayesian}, the differentials $\delta_1,\ldots,\delta_n$ are treated as exchangeable draws from an unknown distribution supported on the observed values, with a non-informative Dirichlet prior on the probability weights. The posterior of the weights is $\mathbf{w}\sim\mathrm{Dirichlet}(1,\ldots,1)$, and each draw gives $\vartheta(\mathbf{w})=\sum_{t}w_t\delta_t$. We report $\Pr(\vartheta<0\mid\text{data})$, the posterior probability that model $A$ has a lower expected loss than model $B$, from $20{,}000$ draws; all comparisons within a market and horizon use the same draws. At $h=1$ the weights are assigned to single days, which treats the one-step loss differentials as exchangeable; if the differentials are persistent, as in the episode examined in Section~\ref{sec:emp_forecast}, these probabilities are too extreme, and they should be interpreted with that qualification. For $h>1$ consecutive forecasts overlap, so the weights are assigned to consecutive blocks of $h$ observations rather than to single days.

\subsection{Forecasting Results}
\label{sec:emp_forecast}

Table~\ref{tab:forecast} compares the one-step-ahead
forecasting performance of the five models for the
S\&P~500 in 2025 using three loss measures, posterior
probabilities obtained from the Bayesian bootstrap,
and supplementary Diebold-Mariano (DM) statistics.

Panel~A shows that HTARR achieves the lowest values
of all three loss measures, with the largest improvement
over CARR under RMSE. CoTARR also improves upon CARR
across all three criteria, whereas TARR performs
slightly worse than CARR under RMSE and MAD.
Although the predictive gains of HTARR are modest,
its favorable performance is consistent across
different loss functions.

Panels~B and~C provide a Bayesian comparison of
predictive performance. The posterior probabilities
that HTARR has a lower expected loss than CARR are
$0.95$, $0.74$, and $0.95$ under squared error,
absolute error, and QLIKE, respectively.
The corresponding probabilities against TARR are
$0.99$, $0.88$, and $0.86$, highlighting the potential
predictive benefits of incorporating hysteretic regime
transitions. The posterior probabilities also favor
HTARR over CoTARR, although the two models exhibit
comparable predictive performance under QLIKE.

The structural-break benchmark, SEGCARR, improves
upon CARR under RMSE and QLIKE but performs less
favorably under MAD. Its forecasts generally exceed
those of CARR, which may partly explain its favorable
performance under squared error during periods of
large price ranges. The posterior probabilities
favor HTARR over SEGCARR across all three loss
functions, particularly under absolute error.
As a supplementary evaluation, Panel~D reports the
DM statistics, which consistently favor HTARR over
CARR across the three loss functions, although the
evidence remains modest.

\begin{figure}[htbp]
\centering
\includegraphics[width=0.88\textwidth]{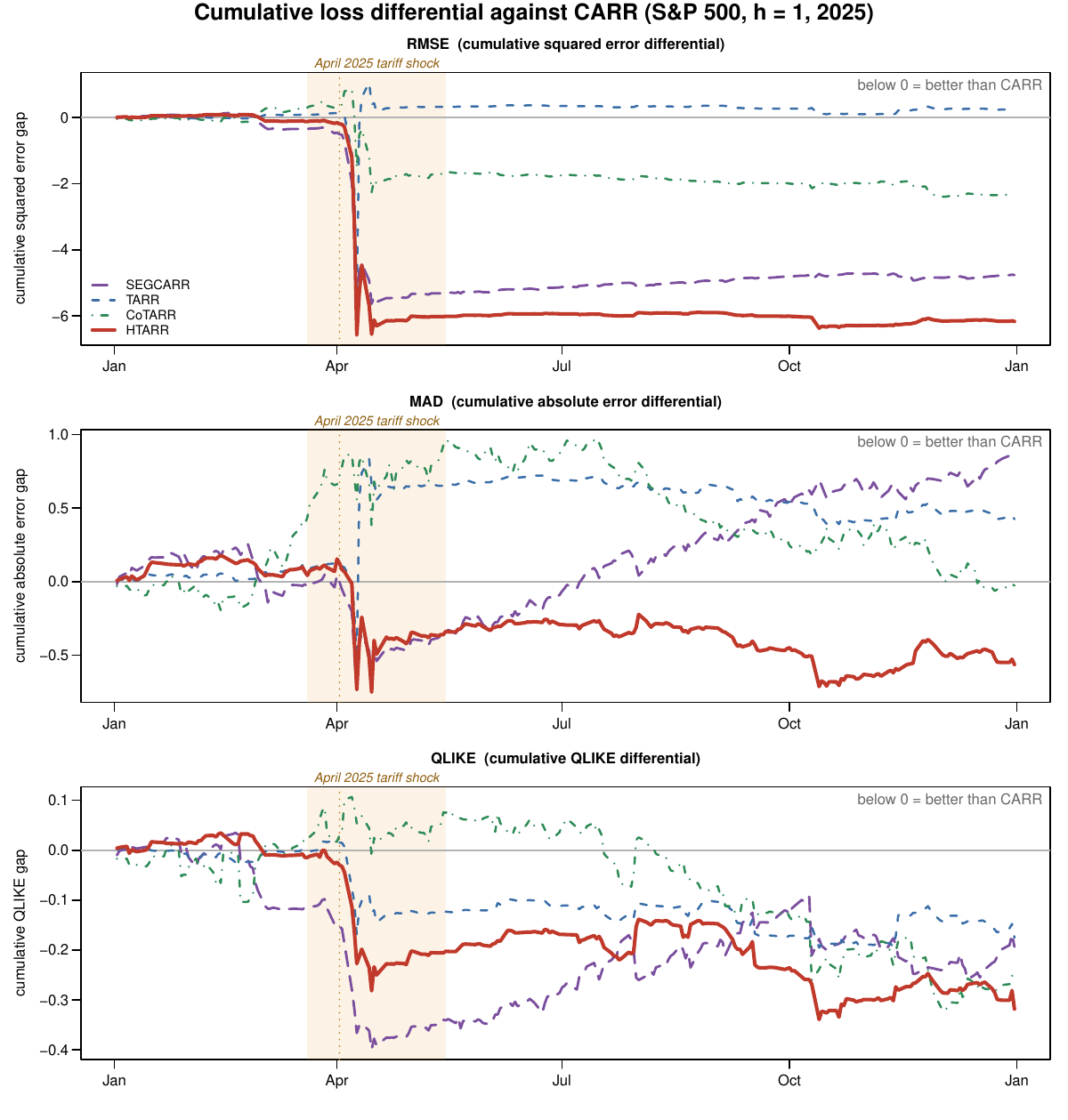}
\caption{Cumulative loss differential against the CARR benchmark, S\&P~500, $h=1$, 2025. Each panel accumulates the per-period loss differential of the competing model, SEGCARR or a threshold model, minus CARR, so that a downward path indicates more accurate forecasts than the benchmark. The shaded region marks 20~March to 15~May 2025, the volatile episode that followed the U.S. tariff announcement of 2~April 2025 (dotted line).}
\label{fig:cumloss}
\end{figure}

\begin{table}[htbp]
\centering
\caption{One-step-ahead out-of-sample forecasting performance
for the S\&P~500, 2025}
\label{tab:forecast}
\small
\renewcommand{\arraystretch}{0.9}
\setlength{\tabcolsep}{7pt}

\begin{threeparttable}
\begin{tabular}{lrrrrr}
\toprule
Criterion & CARR & SEGCARR & TARR & CoTARR & HTARR \\
\midrule
\multicolumn{6}{l}{{Panel A: Forecast loss}} \\[2pt]
RMSE
& $0.7454$
& $0.7325\;(1.73\%)$
& $0.7460\;(-0.08\%)$
& $0.7391\;(0.85\%)$
& $0.7286\;(2.25\%)$ \\
MAD
& $0.4085$
& $0.4120\;(-0.86\%)$
& $0.4102\;(-0.42\%)$
& $0.4084\;(0.02\%)$
& $0.4063\;(0.54\%)$ \\
QLIKE
& $0.0918$
& $0.0910\;(0.87\%)$
& $0.0911\;(0.76\%)$
& $0.0907\;(1.20\%)$
& $0.0905\;(1.42\%)$ \\[4pt]

\multicolumn{6}{l}{Panel B: Posterior probability
$\Pr(L_j<L_{\mathrm{CARR}})$} \\[2pt]
Squared error
& -- & $0.94$ & $0.53$ & $0.83$ & $0.95$ \\
Absolute error
& -- & $0.13$ & $0.42$ & $0.51$ & $0.74$ \\
QLIKE
& -- & $0.77$ & $0.85$ & $0.81$ & $0.95$ \\[4pt]

\multicolumn{6}{l}{Panel C: Posterior probability
$\Pr(L_{\mathrm{HTARR}}<L_j)$} \\[2pt]
Squared error
& -- & $0.82$ & $0.99$ & $0.96$ & -- \\
Absolute error
& -- & $0.98$ & $0.88$ & $0.75$ & -- \\
QLIKE
& -- & $0.68$ & $0.86$ & $0.58$ & -- \\[4pt]

\multicolumn{6}{l}{{Panel D: Supplementary DM statistics against CARR}} \\[2pt]
Squared error
& -- & $-1.323$ & $0.035$ & $-0.901$ & $-1.334$ \\
Absolute error
& -- & $1.099$ & $0.341$ & $-0.031$ & $-0.619$ \\
QLIKE
& -- & $-0.753$ & $-1.015$ & $-0.882$ & $-1.555$ \\
\bottomrule
\end{tabular}
\begin{tablenotes}[flushleft]
\footnotesize
\item[] \textit{Notes.} Results are based on 250
one-step-ahead forecasts. Values in parentheses in
Panel~A denote percentage improvements over CARR.
Let $L_j$ denote the expected forecast loss of model $j$
under the corresponding loss function.
Panels~B and~C report posterior probabilities based on
$20{,}000$ Bayesian bootstrap draws.
Negative DM statistics in Panel~D favor model $j$ over CARR.
\end{tablenotes}
\end{threeparttable}
\end{table}
The cumulative per-period loss differentials against CARR presented in Figure~\ref{fig:cumloss} demonstrate that the empirical advantage of the HTARR model is largely realized during a single volatility period. Under squared error, $96\%$ of the total cumulative reduction ($6.17$) is earned between March~20 and May~15, leaving a virtually flat path for the remainder of the year. This episode-driven gain represents $72\%$ of the total absolute-error advantage ($-0.563$) and $59\%$ of the QLIKE gain. Outside this period, HTARR's outperformance persists only as a slight downward trajectory in the second half of the year, adding $-0.271$ under absolute error and $-0.150$ under QLIKE from July onward. In comparison, the TARR model accumulates higher losses than CARR ($+0.23$ for squared error and $+0.42$ for absolute error), while CoTARR secures a squared-error reduction of $2.33$, less than half of HTARR's improvement. HTARR therefore ranks first on all three criteria, but its advantage is concentrated in a single stress episode around April 2025. When the forecasts between March~20 and May~15 are excluded, the posterior probability that HTARR has a lower expected loss than CARR falls to 0.75 for squared error and 0.82 for QLIKE.
Figure~\ref{fig:cumloss} also shows the path of SEGCARR. The SEGCARR path falls nearly as far as that of HTARR in the episode, and under QLIKE it reaches $-0.40$ in mid-April, below HTARR. After the episode, however, it rises under all three losses. Its squared-error gain over CARR is $5.30$ on May~15 and $4.76$ at the end of the year; under QLIKE its gain shrinks from $0.34$ to $0.19$ over the same months, while that of HTARR grows from $0.20$ to $0.32$; and under absolute error SEGCARR moves from a gain of $0.35$ to a loss of $0.86$. The break adjustment therefore helps in the stress episode, where a higher forecast is needed, and loses accuracy on the ordinary days that make up most of the year, whereas HTARR keeps the gain it earns in the episode.

Table~\ref{tab:forecast_twii} presents the one-step-ahead
forecasting results for the TAIEX in 2025.
Panel~A shows that HTARR achieves the lowest RMSE and
QLIKE, with improvements over CARR of $4.68\%$ and
$4.22\%$, respectively, while CoTARR achieves the
lowest MAD. Compared with the S\&P~500, HTARR exhibits
greater predictive improvements over CARR across
all three loss measures. The structural-break benchmark,
SEGCARR, yields forecast losses comparable to those
of CARR.

The Bayesian comparisons in Panels~B and~C provide
further support for HTARR. The posterior probabilities
that HTARR has a lower expected loss than CARR exceed
$0.99$ under squared error and are $0.76$ and $0.96$
under absolute error and QLIKE, respectively.
The pairwise comparisons provide particularly strong
evidence favoring HTARR over TARR and SEGCARR under
squared error and QLIKE, highlighting the potential
predictive benefits of incorporating hysteretic regime
transitions rather than relying on a single threshold
or structural breaks alone. The comparison with CoTARR
also favors HTARR under squared error and QLIKE, with
posterior probabilities of $0.89$ and $0.75$,
respectively, although CoTARR remains preferable
under absolute error.

As a supplementary evaluation, the DM statistics in
Panel~D favor HTARR over CARR across all three loss
functions, with the strongest evidence under squared
error. The stronger predictive performance of HTARR
for the TAIEX is consistent with the earlier estimation
results, which indicate substantially lower posterior
uncertainty about the hysteresis thresholds and more
distinct regime-specific dynamics. These findings
provide empirical support for incorporating hysteretic
regime transitions into daily price range dynamics.

\begin{table}[htbp]
\centering
\caption{One-step-ahead out-of-sample forecasting performance
for the TAIEX, 2025}
\label{tab:forecast_twii}
\small
\renewcommand{\arraystretch}{0.9}
\setlength{\tabcolsep}{7pt}

\begin{threeparttable}
\begin{tabular}{lrrrrr}
\toprule
Criterion & CARR & SEGCARR & TARR & CoTARR & HTARR \\
\midrule
\multicolumn{6}{l}{Panel A: Forecast loss} \\[2pt]
RMSE
& $0.6371$
& $0.6362\;(0.14\%)$
& $0.6303\;(1.07\%)$
& $0.6166\;(3.22\%)$
& $0.6073\;(4.68\%)$ \\
MAD
& $0.4058$
& $0.4068\;(-0.25\%)$
& $0.4035\;(0.57\%)$
& $0.3965\;(2.29\%)$
& $0.4008\;(1.23\%)$ \\
QLIKE
& $0.0876$
& $0.0874\;(0.23\%)$
& $0.0876\;(0.00\%)$
& $0.0852\;(2.74\%)$
& $0.0839\;(4.22\%)$ \\[4pt]

\multicolumn{6}{l}{Panel B: Posterior probability
$\Pr(L_j<L_{\mathrm{CARR}})$} \\[2pt]
Squared error
& -- & $0.76$ & $0.89$ & $0.98$ & $>0.99$ \\
Absolute error
& -- & $0.28$ & $0.75$ & $0.99$ & $0.76$ \\
QLIKE
& -- & $0.70$ & $0.55$ & $0.98$ & $0.96$ \\[4pt]

\multicolumn{6}{l}{Panel C: Posterior probability
$\Pr(L_{\mathrm{HTARR}}<L_j)$} \\[2pt]
Squared error
& -- & $>0.99$ & $>0.99$ & $0.89$ & -- \\
Absolute error
& -- & $0.82$ & $0.70$ & $0.21$ & -- \\
QLIKE
& -- & $0.95$ & $0.96$ & $0.75$ & -- \\[4pt]

\multicolumn{6}{l}{Panel D: Supplementary DM
statistics against CARR} \\[2pt]
Squared error
& -- & $-0.669$ & $-1.117$ & $-1.677$ & $-2.228$ \\
Absolute error
& -- & $0.547$ & $-0.676$ & $-2.113$ & $-0.734$ \\
QLIKE
& -- & $-0.481$ & $-0.035$ & $-1.819$ & $-1.619$ \\
\bottomrule
\end{tabular}
\begin{tablenotes}[flushleft]
\footnotesize
\item[] \textit{Notes.} Results are based on 243
one-step-ahead forecasts. Values in parentheses in
Panel~A denote percentage improvements over CARR.
Let $L_j$ denote the expected forecast loss of model $j$
under the corresponding loss function.
Panels~B and~C report posterior probabilities based on
$20{,}000$ Bayesian bootstrap draws.
Negative DM statistics in Panel~D favor model $j$ over CARR.
\end{tablenotes}
\end{threeparttable}
\end{table}

\subsection{Longer-Horizon Forecasting}
\label{sec:emp_multi}

Tables~\ref{tab:forecast_h5} and~\ref{tab:forecast_h22}
reveal contrasting forecasting performance across the
two markets. For the TAIEX, HTARR consistently achieves
the lowest losses under all three criteria at both
horizons, with substantial posterior support for its
predictive advantages over the competing models.
For the S\&P~500, the predictive advantage of HTARR
is less evident at longer horizons. At $h=5$,
SEGCARR achieves the lowest RMSE and QLIKE, while
CoTARR achieves the lowest MAD. At $h=22$, CoTARR
outperforms all competing models under the three
loss criteria, and the Bayesian bootstrap probabilities
favoring HTARR over CARR do not exceed $0.02$.

These findings are consistent with the differences in
threshold uncertainty across the two markets.
The relatively concentrated threshold posterior for
the TAIEX coincides with the predictive advantages
of HTARR across all horizons, whereas the greater
threshold uncertainty for the S\&P~500 coincides
with more limited predictive gains at longer horizons.
The structural-break adjustment in SEGCARR provides
limited and criterion-dependent improvements over CARR.
Taken together, these findings suggest that the predictive
benefits of hysteresis vary across markets and forecast
horizons.

\begin{table}
\centering
\footnotesize
\renewcommand{\arraystretch}{0.85}
\setlength{\tabcolsep}{12pt}
\begin{threeparttable}
\caption{Five-step-ahead forecasting performance (2025).}
\label{tab:forecast_h5}
\begin{tabular}{lrrrrr}
\toprule
Criterion & CARR & SEGCARR & TARR & CoTARR & HTARR \\
\midrule
\multicolumn{6}{l}{\textit{S\&P 500 ($n=246$)}} \\
\multicolumn{6}{l}{Forecast losses} \\
RMSE  & 1.0191 & \textbf{1.0172} & 1.0287 & 1.0237 & 1.0218 \\
MAD   & 0.5245 & 0.5388 & 0.5275 & \textbf{0.5201} & 0.5259 \\
QLIKE & 0.1615 & \textbf{0.1603} & 0.1618 & 0.1635 & 0.1606 \\
\addlinespace[2pt]
\multicolumn{6}{l}{Bayesian bootstrap probabilities favoring HTARR} \\
RMSE  & 0.34 & 0.18 & 0.96 & 0.51 & -- \\
MAD   & 0.28 & 0.99 & 0.64 & 0.17 & -- \\
QLIKE & 0.65 & 0.49 & 0.77 & 0.65 & -- \\
\midrule
\multicolumn{6}{l}{\textit{TAIEX ($n=239$)}} \\
\multicolumn{6}{l}{Forecast losses} \\
RMSE  & 0.7753 & 0.7743 & 0.7727 & 0.7756 & \textbf{0.7435} \\
MAD   & 0.4487 & 0.4476 & 0.4474 & 0.4441 & \textbf{0.4356} \\
QLIKE & 0.1215 & 0.1208 & 0.1215 & 0.1210 & \textbf{0.1114} \\
\addlinespace[2pt]
\multicolumn{6}{l}{Bayesian bootstrap probabilities favoring HTARR} \\
RMSE  & $>0.99$ & $>0.99$ & $>0.99$ & $>0.99$ & -- \\
MAD   & 0.91 & 0.89 & 0.95 & 0.73 & -- \\
QLIKE & $>0.99$ & $>0.99$ & $>0.99$ & $>0.99$ & -- \\
\bottomrule
\end{tabular}
\begin{tablenotes}[flushleft]
\footnotesize
\item[] \textit{Notes.} Bold indicates the lowest forecast loss.
Bayesian bootstrap probabilities indicate the probability that
HTARR achieves a lower expected loss than each competing model,
based on 20,000 draws. The probabilities for RMSE comparisons
use squared error loss, while those for MAD and QLIKE use
absolute error and QLIKE losses, respectively.
\end{tablenotes}
\end{threeparttable}
\end{table}

\begin{table}
\centering
\footnotesize
\renewcommand{\arraystretch}{0.85}
\setlength{\tabcolsep}{12pt}
\begin{threeparttable}
\caption{Twenty-two-step-ahead forecasting performance (2025).}
\label{tab:forecast_h22}
\begin{tabular}{lrrrrr}
\toprule
Criterion & CARR & SEGCARR & TARR & CoTARR & HTARR \\
\midrule
\multicolumn{6}{l}{\textit{S\&P 500 ($n=229$)}} \\
\multicolumn{6}{l}{Forecast losses} \\
RMSE  & 1.0783 & 1.0771 & 1.0832 & \textbf{1.0743} & 1.0806 \\
MAD   & 0.5720 & 0.6131 & 0.5765 & \textbf{0.5670} & 0.5757 \\
QLIKE & 0.2059 & 0.2066 & 0.2097 & \textbf{0.2019} & 0.2079 \\
\addlinespace[2pt]
\multicolumn{6}{l}{Bayesian bootstrap probabilities favoring HTARR} \\
RMSE  & 0.02    & 0.45 & 0.87 & 0.07 & -- \\
MAD   & $<0.01$ & 0.97 & 0.60 & 0.07 & -- \\
QLIKE & 0.02    & 0.49 & 0.81 & 0.03 & -- \\
\midrule
\multicolumn{6}{l}{\textit{TAIEX ($n=222$)}} \\
\multicolumn{6}{l}{Forecast losses} \\
RMSE  & 0.7855 & 0.7843 & 0.7808 & 0.7766 & \textbf{0.7732} \\
MAD   & 0.4258 & 0.4262 & 0.4175 & 0.4172 & \textbf{0.4115} \\
QLIKE & 0.1344 & 0.1334 & 0.1336 & 0.1307 & \textbf{0.1294} \\
\addlinespace[2pt]
\multicolumn{6}{l}{Bayesian bootstrap probabilities favoring HTARR} \\
RMSE  & $>0.99$ & 0.97 & 0.99 & 0.92 & -- \\
MAD   & 0.97    & 0.95 & 0.91 & 0.93 & -- \\
QLIKE & 0.99    & 0.95 & 0.98 & 0.87 & -- \\
\bottomrule
\end{tabular}
\begin{tablenotes}[flushleft]
\footnotesize
\item[] \textit{Notes.} Bold indicates the lowest forecast loss.
Bayesian bootstrap probabilities indicate the probability that
HTARR achieves a lower expected loss than each competing model,
based on 20,000 draws. The probabilities for RMSE comparisons
use squared error loss, while those for MAD and QLIKE use
absolute error and QLIKE losses, respectively.
\end{tablenotes}
\end{threeparttable}
\end{table}

\section{Conclusion}\label{conclusion}

This study develops the HTARR model to capture path-dependent
regime transitions, regime-specific persistence, and delayed
adjustment to volatility shocks. The hysteresis mechanism
reduces excessive regime switching and distinguishes temporary
range fluctuations from persistent changes in market conditions.

From a computational perspective, we employ a blockwise MCMC
algorithm that combines adaptive Metropolis-Hastings updates
with direct sampling of the discrete delay parameter.
The algorithm accommodates likelihood discontinuities and
parameter constraints, while the data-dependent threshold
prior facilitates numerical implementation. Joint posterior
inference accounts for uncertainty in the model parameters,
regime sequences, switching frequencies, regime durations,
and multi-step forecasts.

The simulation results demonstrate satisfactory parameter
estimation and generally improved posterior precision with
increasing sample size. Under hysteresis, HTARR more accurately
characterizes switching frequencies and regime durations than
TARR. The misspecification experiments reveal that the ordered
threshold prior yields a positive estimated band width even
in the absence of hysteresis, highlighting the importance of
examining the joint posterior distribution of the thresholds
rather than relying solely on the estimated band width.

The empirical results demonstrate the practical relevance of HTARR in capturing recurring market conditions and reducing excessive regime switching. HTARR achieves the lowest one-step-ahead squared-error and QLIKE losses in both markets, with predictive advantages extending to longer forecast horizons for the TAIEX. These findings highlight the potential benefits of incorporating path-dependent regime transitions into price range dynamics. Future research may extend the proposed framework to a multivariate setting to account for cross-asset dependence and investigate the transmission of market conditions across financial markets.

\nonblind{%
\section*{Acknowledgements}
Cathy W. S. Chen receives support from the National Science and Technology Council, Taiwan, under Grant No. NSTC 115-2123-M-035-001. Edward M. H. Lin receives support from the National Science and Technology Council, Taiwan, under Grant No. NSTC 113-2118-M-029-001-MY2.
}%
\blindonly{%
\section*{Acknowledgements}
Acknowledgements and funding details are removed for blind review.
}
\nonblind{%
\section*{Data Availability}

The financial time series analyzed in this study are publicly
available from Yahoo Finance at
\url{https://finance.yahoo.com/}.
}%
\section*{Declaration of Generative AI Use}

During the preparation of this work, the authors used ChatGPT (OpenAI) and Claude (Anthropic) to support English-language editing and improve the clarity of the manuscript. The authors carefully reviewed and edited the suggestions generated by these tools and take full responsibility for the content of the published article.

\bibliographystyle{apalike}
\bibliography{reference}
\end{document}